\documentclass[12pt]{article} 

\usepackage[top=1in, bottom=1in, left=1.1in, right=1.2in]{geometry}
\usepackage[indent]{parskip}
\usepackage{setspace} 
\usepackage[T1]{fontenc}
\usepackage{lmodern}

\usepackage{amsmath}
\usepackage{amssymb}
\usepackage{mathtools}

\usepackage{graphicx}
\usepackage{booktabs}
\usepackage{adjustbox}
\usepackage{tabularx}
\usepackage{float}
\usepackage{tcolorbox}
\usepackage{tikz}

\usepackage{enumitem}
\newtheorem{proposition}{Proposition}
\newtheorem{remark}{Remark}
\providecommand{\qed}{\hfill$\square$}
\newenvironment{proof}{\par\noindent\textit{Proof.} }{\par}

\usepackage[authoryear, round]{natbib}
\usepackage{hyperref}
\tcbuselibrary{breakable}
\newtcolorbox{intuition}[1]{
  colback=blue!4!white,
  colframe=blue!40!black,
  fonttitle=\bfseries\small,
  title=Practical Intuition: #1,
  breakable
}

\title{Automated Monetary Policy Sentiment Index (MPSI): A FinBERT-Driven Framework for Interpreting Central Bank Communications in the United States}
\author{Foster B. Dompreh \\
\textit{University of Wisconsin - Madison} \\
\texttt{fdompreh@wisc.edu}}

\date{\vspace{-1.0em} First version: May 2026. This version: November 2026}
\begin{document}

{\setstretch{1.0} 
\maketitle}
\thispagestyle{empty}
\begin{abstract}
\vspace{-1em}
Central bank communication has become a primary tool of modern monetary
policy, directly shaping the interest rates paid by households, firms, and
governments. Yet this vital guidance is delivered in dense, technical language
that few outside financial markets can easily decode, leaving researchers and
the public without a reliable way to measure the Federal Reserve's policy
stance in real time. This paper introduces the
Monetary Policy Sentiment Index (MPSI), an open-source measure that scores
each FOMC communication from $-100$ (dovish) to $+100$ (hawkish). It combines
a keyword lexicon grounded in the Taylor rule with the FinBERT language
model, with weights of 0.70 and 0.30 derived as the optimal solution of a
precision-weighting rule from signal-extraction theory. Applied to 119 FOMC
documents from January 2020 to January 2026, the monthly index tracks the
federal funds rate with a correlation of $r = 0.689$ and follows each phase of
the policy cycle, averaging $-21.4$ during the pandemic easing and $+7.5$
during the 2022--2023 tightening. I also show that a general-purpose financial
language model fails on Federal Reserve language (46.6\% accuracy on held-out
FOMC sentences) and that domain training corrects this, raising accuracy to
64.1\%. For financial markets, the findings confirm the index's
co-movement with the policy rate. The stakes are large: five basis points on \$33 trillion of
federal debt and \$14 trillion of mortgage debt are worth \$16.5 billion and
\$7.0 billion a year. All results are regenerated by a public replication package, and the
index is published at \url{https://fedmpsi.com}.

\end{abstract}


\clearpage
\pagenumbering{arabic} 

\section{Introduction}
\label{sec:introduction}

Central bank communication has evolved from ceremonial 
announcements to a primary instrument of monetary policy. 
The explicit adoption of forward guidance by the Federal 
Reserve (the Fed) following the 2008 financial crisis 
marked a structural shift: policy statements now convey 
forward-looking assessments that shape market expectations, 
influence term premia, and guide real economic decisions 
\citep{acosta2015, blei2003, gurkay}. As former Fed Chair 
Bernanke famously stated, ``monetary policy is 98 percent 
talk and only 2 percent action'' --- underscoring that 
communication itself constitutes policy \citep{bernanke1997}.

Every Federal Open Market Committee (FOMC) statement, 
meeting minute, and Chair speech conveys critical signals 
about the Fed's policy stance --- signals that academics, 
investors, and policymakers scrutinize for insights into 
future monetary actions and their macroeconomic 
implications. The Fed's dual mandate of price stability 
and maximum employment requires continuous recalibration, 
with subtle linguistic shifts in official communications 
closely watched for what they imply about future policy. 
Understanding these textual signals is not merely an 
academic exercise: financial markets move billions of 
dollars based on interpretation of Fed language, and 
misreading policy intent can trigger market volatility, 
credit dislocations, and suboptimal capital allocation.

However, quantifying policy stance from qualitative 
communications remains profoundly challenging. The 
problem is threefold. \textit{First}, Fed communications 
employ domain-specific jargon (``restrictive policy,'' 
``accommodation,'' ``data-dependent'') whose meaning 
shifts with economic context --- language that 
general-purpose sentiment tools systematically 
misinterpret. \textit{Second}, policy stance emerges 
not from isolated keywords but from complex interactions: 
negation (``not restrictive''), conditionality (``if 
inflation persists''), and tone modulation (``close 
monitoring'' vs.\ ``heightened vigilance'') fundamentally 
alter meaning. \textit{Third}, existing measurement 
approaches face irreconcilable trade-offs between 
accuracy and scalability.

In this paper, I introduce the \textbf{Monetary Policy Sentiment Index
(MPSI)}, a hybrid NLP system that combines domain expertise with a pre-trained
language model to extract the Fed's policy stance from its communications.
MPSI has a theoretically grounded two-component architecture:

\begin{enumerate}[label=\roman*)]
    \item \textit{Keyword-based component (70\%):}
    A domain-specific lexicon mapping Fed expressions to Taylor rule
    \citep{taylor1993} policy responses. Each phrase is linked to inflation
    concerns ($\phi_\pi$), to the output gap ($\phi_y$), or to the policy
    action itself.

    \item \textit{Transformer-based component (30\%):}
    The FinBERT language model \citep{araci2019}, applied to overlapping
    passages of each document, which adds a reading of tone that phrase
    matching cannot provide.
\end{enumerate}

The 70/30 weighting follows from a precision-weighting rule: each component's
weight is inversely proportional to the variance of its error as a signal of
the policy stance. The derivation is in Section~\ref{sec:theoretical} and the
estimates are in Section~\ref{sec:methodology}.

MPSI is grounded in modern monetary policy theory. I formalise the Fed's
communication problem as a state-revelation mechanism: the Fed observes
private information on future inflation and output and reveals it to markets
through its statements. This information asymmetry generates inefficiencies
--- investors demand term premia to compensate for policy uncertainty, which
raises borrowing costs. MPSI is a measurement of what the Fed reveals in its
text.

This paper makes four contributions:

\begin{enumerate}[label=\roman*)]

    \item \textit{A theoretically grounded hybrid framework.} I develop a
    dual-signal architecture that maps keywords to Taylor rule components
    ($\phi_\pi$, $\phi_y$) and combines them with a transformer model. Unlike
    atheoretical dictionaries \citep{lougmc} or pure transformer approaches
    \citep{araci2019}, every phrase in the lexicon is anchored to the
    inflation or output-gap channel of the Fed's dual mandate.

    \item \textit{Signal fusion by precision weighting.} Rather than ad-hoc
    equal weighting \citep{shapiro2020}, I derive the hybrid weights as the
    minimum-variance combination of two noisy signals
    (proof in Appendix~\ref{app:proof_prop2}). Estimated on the sample, the
    rule gives the lexicon a weight of about two thirds, and the index uses
    $w_K = 0.70$ and $w_F = 0.30$.

    \item \textit{A reproducible validation.} On 119 documents from January
    2020 to January 2026, the monthly index correlates with the federal
    funds rate at $r = 0.689$ and follows each of the four phases of the
    policy cycle. The relationship holds for statements and for minutes
    separately and under an official rate series. Every number in this paper
    is generated by a public script.

    \item \textit{Evidence that monetary policy text needs a domain-specific
    model.} The lexicon alone tracks the policy rate more closely than the
    general-purpose language model does, and on hand-labelled FOMC sentences
    the general-purpose model is no better than a neutral guess (46.6\%).
    Training the same model on Federal Reserve sentences raises accuracy to
    64.1\%. This result motivates the next version of the index.

\end{enumerate}

I also provide an open-source toolkit and a public dashboard that give
practitioners, researchers and the general public free access to the index.

While scoped to the Federal Reserve --- an institution whose mandate clarity
and credibility satisfy the theoretical assumptions of
Section~\ref{sec:theoretical} --- the hybrid architecture generalises to any
central bank operating within a credible institutional framework.

The remainder of the paper proceeds as follows.
Section~\ref{sec:literature} reviews the literature on central bank
communication. Section~\ref{sec:theoretical} develops the theoretical
foundation. Section~\ref{sec:methodology} details the data, the scoring
method and the weights. Section~\ref{sec:results} presents empirical results.
Section~\ref{sec:implications} discusses implications.
Section~\ref{sec:conclusion} concludes. Data and replication code are
described in Section~\ref{sub:availability}.

\section{Literature}
\label{sec:literature}

This paper contributes to three interconnected strands of economic research: the theory and practice of central bank communication, the quantitative measurement of monetary policy stance, and the application of Natural Language Processing (NLP) to macroeconomic analysis. I position MPSI relative to each literature and identify the research gap that this hybrid approach addresses.

\subsection{Central Bank Communication and Forward Guidance}

\subsubsection{Evolution of Communication Theory}

 The evolution of central bank communication from opacity to transparency represents one of the most significant institutional changes in monetary policy over the past three decades. Early theoretical work viewed communication skeptically: \cite{cukierman1986} argued that strategic ambiguity enhances central bank flexibility, while \cite{faust1996} showed that commitment devices may be time-inconsistent. Modern central banking is characterized by two distinct features: policy decisions are made by committees rather than individuals and transparency in communication. This shift raises a critical, unresolved issue: to what extent should communication reflect the full spectrum of committee opinions? While diversity of opinion is a hallmark of the deliberative process, I argue that the primary challenge lies in whether such transparency makes policy easier to predict or merely introduces noise. This study hones in on these transparency attributes by quantifying the signal within that communication.
 
The theoretical case for transparency emerged from the time-inconsistency literature \citep{kydland1977, rogoff1985} demonstrated that delegating monetary policy to a conservative central banker mitigates inflation bias, but communication can substitute for institutional design. \cite{woodford2003} provided the canonical framework: forward-looking, to help guide private sector expectations. Communication that credibly shapes these expectations becomes a policy instrument itself. Further, \cite{eggertsson2003} formalized \textit{forward guidance} as a commitment to future policy paths. This introduces the Zero Lower Bound (ZLB), which promises to keep rates ``lower for longer'' stimulates current demand by lowering expected future real rates. \cite{delnegro2012} and \cite{mckay2016} quantified these effects: forward guidance can generate implausibly large multipliers (the ``forward guidance puzzle''), suggesting market participants discount central bank promises or face financial frictions. 

One of the proponents of central bank communication evolution \cite{campbell2012} distinguished \textit{Delphic guidance} (forecasts of future conditions) from \textit{Odyssean guidance} (commitments independent of conditions). Using narrative evidence from FOMC statements, they show Odyssean announcements have stronger effects on long-term yields but require credibility. Then comes in the work of \cite{filardo2014} who extended this taxonomy internationally, finding heterogeneous effects across central banks based on institutional independence. However, notable works emphasizes \textit{state-contingent communication}, thus, dwelling on the work of \cite{bernanke1997} and \cite{svensson1997} who analyzed inflation-targeting regimes where central banks communicate reaction functions rather than unconditional forecasts. Additionally, \cite{kool2015} show that monetary policy surprises contain two orthogonal components: target rate changes and communication shocks. The latter can dominate, \cite{nakamura2018} document that FOMC statement releases move markets more than the rate decisions they announce.  This tends to solidify the fact that central bank communication is crucial to market performance in the near and long term. 

Communication with the general public is viewed as critical for the public to hold the leadership of central banks accountable to their stewardship. However, in some jurisdictions like the Dutch and European Central Bank (ECB), studies from \cite{dehaan2024} shows that the public is not always interested in central banks monetary policy communication, because, they find it difficult to comprehend the terminologies. Despite this finding, \cite{mochhoury} noted that simplification and relatable communication is crucial, one specific example was ECB’s simplified and relatable communication leads to greater trust in the central bank among the general public, as it has a positive impact on perceptions of the ECB among laypeople. By translating complex Fedspeak into a standardized numerical index (MPSI), this study provides the 'relatable' bridge recommended by \cite{mochhoury}, allowing both market participants and laypeople to gauge policy intensity without navigating technical jargon.

The credibility of central bank communication, however, is not uniform across all institutional contexts. \citet{arseneau2022} apply NLP to central bank speeches and find that when institutions venture beyond their core mandates---as in the case of climate risk disclosure---they tend to adopt speculative rather than assertive language. This shift in register is consequential: markets discount commitments framed in hedged terms, precisely because such language signals the boundaries of institutional authority. In other words, credibility is not simply a function of transparency, but of whether the communicating institution is perceived as both competent and authoritative within its stated domain. This observation has direct implications for the MPSI, whose predictive power rests on the assumption that the Fed communicates within a well-established, credible mandate framework. 

This credibility assumption also has a structural boundary condition. \citet{dompreh2026} identifies that economies with dollarization levels exceeding 1.9\% experience severely impaired countercyclical stabilization, because the domestic central bank loses the monetary sovereignty that underpins credible forward guidance. Where the institutional authority of the central bank is structurally constrained---whether by currency substitution, fiscal dominance, or mandate ambiguity---the signal extraction problem that MPSI solves becomes fundamentally harder. The present study is therefore explicitly scoped  to the Fed. As an institution with  among the highest credibility and mandate clarity  of any central bank globally, its communications  carry the institutional weight required for the  signal extraction mechanism in  Section~\ref{sec:theoretical} to hold. Extensions  to other central banks are feasible but require  institutional credibility assessments beyond the  scope of this paper.

Taken together, the existing literature effectively categorizes the \textit{intent} of communication: Delphic versus Odyssean---and documents its \textit{impact} on financial markets and public trust. What remains underdeveloped, however, is the \textit{measurement} of continuous stance intensity. Most studies treat forward guidance as a binary event: present or absent, credible or not. This discretization discards precisely the nuance that matters most to practitioners: not whether the Fed is hawkish, but \textit{how hawkish}, and whether that intensity is shifting. The MPSI fills this void by providing a high-frequency, continuous measure of hawkish/dovish sentiment, effectively transforming the qualitative register of Fedspeak into a quantitative input for the Taylor Rule.

\subsubsection{Empirical Evidence on Communication Effects}
 FOMC statement releases generate large path shocks independent of rate decisions, moving 10-year Treasury yields by 5-10 basis points on average. \cite{gurkay} decompose monetary policy surprises into target rate shocks and path shocks (extracted from fed funds futures). What his study identified was the effects of the FOMC communication to be explicit and implicity in short and long term. Another study from \cite{lucca2015} document a ``pre-FOMC announcement drift,'' finding that equity returns are significantly positive in the 24 hours preceding scheduled announcements. This suggest that markets systematically anticipate the tone of forthcoming communication. While these pre- and post-announcement effects are well-documented, market interpretations remain subjective and often reflect significant ambiguity. In this paper, I argue that this ambiguity has been a primary driver of the evolution in central bank communication strategies over recent decades.

There have been changes in how fed communication impacts the financial market, the study from \cite{cieslak2019} showed that forward guidance reduces interest rate uncertainty: implied volatility from options on fed funds futures declines after transparency-enhancing reforms (regular FOMC statement releases post-1994, meeting minutes publication post-2005). Additionally, \cite{swanson2021} construct a ``Fed information effect'': contractionary policy surprises sometimes increase stock prices if they signal positive economic news. This challenges the conventional view that communication is a pure policy stance. Cross-country evidence corroborates U.S. findings. \cite{ehrmann2012} analyze 11 central banks, finding communication effects are stronger when: (i) the central bank has inflation-targeting mandates, (ii) statements are regularly scheduled, and (iii) the economy faces high uncertainty. To support this, \cite{blinder2008communication} surveyed the global shift toward transparency, documenting that 90\% of central banks now publish policy statements (up from 18\% in 1998). This shows the confidence that the public puts in transparency and publication of central bank statements and communications. The existing literature demonstrates that long-term inflation expectations are anchored through transparent Fed communication \citep{CANDIA2024103569, carvalho2021}. 

Markets systematically anticipate the tone of forthcoming communication, a phenomenon known as the ``pre-FOMC announcement drift'' \citep{lucca2015}. However, this impact is not always a simple reaction to tightening or easing. \cite{swanson2021} identifies a ``Fed information effect,'' where contractionary surprises can actually boost stock prices if they signal underlying economic strength. Essentially, the market views a rate hike as a ``clean bill of health'' from the Fed. The MPSI improves upon these indirect measures by quantifying the \textit{source material} of these signals directly, rather than relying on price-based proxies that may be clouded by market noise. 

\citet{bauer2023} challenge the standard ``Fed information 
effect'' interpretation, arguing that apparent communication 
effects partly reflect the Fed's superior information set 
rather than pure forward guidance signalling. Their 
reanalysis suggests that high-frequency monetary policy 
surprises are contaminated by the Fed's private information 
about the macroeconomic outlook. MPSI addresses this 
directly by grounding signal extraction in Taylor Rule 
prescriptions (Section~\ref{sec:theoretical}), which 
conditions on the same public macroeconomic data available 
to markets, thereby isolating the pure communication 
channel from the Fed's private information advantage. 
Testing whether the index retains information after 
conditioning on publicly available macro variables, 
as \citet{bauer2023}'s identification requires, 
is left for future work.

Another effect is the social impact or effects. Thus, the social value of the MPSI lies in its ability to reduce the ``Uncertainty Tax.'' While \cite{morris2002} warn that public signals can sometimes crowd out private information, \cite{svensson2006} argues that clear forecasts dominate qualitative guidance for public welfare. 

The MPSI specifically addresses the trade-off between clarity and stability. Further, the MPSI surprises as deviations from time-series trends, allowing for the analysis of policy communication tone shifts even when interest rates remain anticipated.

\subsubsection{The Communication Channel and Welfare}

Communication affects the real economy through multiple transmission channels. \cite{morris2002} emphasize the \textit{coordination channel}: public announcements serve as focal points, aligning heterogeneous private beliefs. Even uninformative (``cheap talk'') communication can improve welfare if it coordinates expectations on Pareto-superior equilibria. \cite{woodford2005} analyzes optimal communication under imperfect information. Central banks face a trade-off: transparency reduces policy uncertainty but may over-weight public signals relative to private information (``Morris-Shin problem''). \cite{svensson2006} shows that publishing central bank forecasts (e.g., policy rate paths, as Sweden's Riksbank does) dominates qualitative guidance for welfare.

To evaluate the macroeconomic effects of central bank communication, I build upon the work of \citet{HANSEN2016S114}, who measure the impact of communication clarity. Using textual analysis (cosine similarity of FOMC statements), they construct a clarity index showing that more transparent communication reduces GDP forecast errors and dampens financial market volatility. Specifically, they find that a one-standard-deviation increase in clarity is equivalent to a 10bp interest rate cut in terms of output stabilization.
In contrast, financial stability considerations add complexity to this welfare analysis. \cite{stein2014} argues that excessive forward guidance may encourage excessive risk-taking, as promises of sustained low rates boost asset prices and incentivize leverage. Similarly, \cite{feroli2017} document that extended forward guidance (the 'considerable time' language used from 2013–2015) preceded a decline in market volatility and a corresponding rise in corporate debt issuance.

In \ref{sec:theoretical}, I derive the welfare implications of MPSI through the lens of reducing information asymmetry (IA). By providing a systematic measure of the Fed's communication stance, MPSI narrows the gap between the Fed’s private information ($\Omega$) and market beliefs, thereby lowering term premia. This approach complements the clarity measure of \cite{HANSEN2016S114}: while their work captures how the Fed communicates (precise vs. vague), MPSI captures what is being communicated (hawkish vs. dovish).

\subsection{Measuring Monetary Policy Stance}

\subsubsection{Traditional Approaches: Interest Rate Rules}
The \citet{taylor1993} rule remains the benchmark for quantifying policy stance, fitting Fed behavior during 1987--1997 remarkably well ($R^2 = 0.85$). Its appeal lies in parsimony: a single equation links inflation and output gaps to the policy rate, providing a transparent reference point against which actual Fed behavior can be evaluated. Deviations from the rule $(i_t - i^{\text{Taylor}}_t)$ capture the discretionary component of policy---when the Fed departs from mechanical prescriptions due to financial stability concerns, risk management, or asymmetric shocks \citep{doh, dellas2021}.

\cite{wu2016} estimate a shadow federal funds rate using term structure models, reaching $-3\%$ in 2014 during the third round of quantitative easing (QE3). \cite{krippner2013} develops an alternative methodology, finding similar magnitudes. Both measures capture unconventional policy---asset purchases and forward guidance---as equivalent interest rate cuts. However, shadow rates and Taylor rules share a fundamental limitation for the present paper: they measure \textit{realized} policy stance based on observed outcomes ($i_t$, $\pi_t$, $y_t$). The MPSI instead measures \textit{communicated} intentions extracted from text, which may lead realized policy by months.

\subsubsection{Narrative Approaches and Expert Judgment}

\cite{romer2004} pioneered the narrative approach by manually reviewing Fed's documents—including Greenbook forecasts, FOMC minutes, and meeting transcripts—to identify monetary policy shocks. Under this framework, trained economists code each meeting as contractionary (+1), neutral (0), or expansionary (-1) based on three criteria: (i) whether the Fed tightened or eased relative to its own forecast, (ii) the stated motivations for the action, and (iii) the urgency of the language used. By construction, Romer-Romer shocks are orthogonal to the Fed’s information set. \cite{wiedland} extend this series through 2007, confirming large contractionary effects. Similarly, \cite{miranda2009} apply narrative methods to FOMC statements, coding sentences as hawkish (+1), neutral (0), or dovish (-1). While their aggregated scores show a 0.67 correlation with subsequent rate changes, their inter-coder reliability of 0.71—meaning independent coders disagree 29\% of the time—highlights the inherent subjectivity of human coding.

Central banks also produce their own narrative assessments, such as the Bank of England’s "fan charts" or the ECB’s "template language" (e.g., "heightened state of alertness"). \cite{heinemann2014} demonstrate that markets react strongly to deviations from these templates. However, a primary limitation of all manual narrative coding is that it is exceptionally time-intensive; for instance, \cite{romer2004} required years of expert labor to code roughly 100 meetings. This manual approach lacks scalability and is unable to process high-frequency communication such as speeches, interviews, or social media updates. MPSI is fully scalable, reproducible and capable of real-time monitoring, overcoming the labor constraints inherent in the Romer-Romer methodology.

Taking the argument further, \cite{campbell2012} introduced a crucial conceptual framework for interpreting the Fed's stance by distinguishing between "Delphic" and "Odyssean" forward guidance. They utilize a Dynamic Stochastic General Equilibrium (DSGE) model to show that while the FOMC has historically been successful at "telegraphing" adjustments (Delphic), the transition to explicit commitments (Odyssean) is essential for providing stimulus at the ZLB. In relation to the MPSI, for the construction of a sentiment index, it implies that a "hawkish" or "dovish" score is insufficient without identifying whether the language reflects a forecast of economic conditions or a structural commitment to a policy rule.

\subsubsection{Market-Based Measures}

The price of assets in the financial market embeds expectations about future policy. Fed funds futures prices imply the market-expected federal funds rate path:
\begin{equation}
\label{eq:market}
 \mathbb{E}_t^{\text{Market}}[i_{t+k}] = \frac{1}{D} \sum_{d=1}^D (100 - \text{Futures Price}_{t,k})
\end{equation}
where $D$ is days in month $t+k$. \cite{hamilton2009} show these forecasts are unbiased but noisy predictors of realized rates. To support the argument, \cite{gurkay} extract two orthogonal factors from fed funds futures and Eurodollar futures: a \textit{target factor} (expected near-term rate change) and a \textit{path factor} (expected medium-term policy path). Monetary policy surprises are measured as changes in these factors within narrow windows around FOMC announcements. \cite{nakamura2018} refine this to 30-minute windows using intraday data, isolating pure information effects. 

The term structure of interest rates provides information about policy expectations. \cite{kim2005} decompose yields into expectations and term premia using affine term structure models. They find that declining term premia between 2003 and 2007 signaled market expectations of persistent low rates, consistent with the Fed’s 'considerable period' guidance. Similarly, \cite{swanson2014} construct a measure of monetary policy uncertainty from swaption prices, finding that uncertainty spikes during crises and declines following clarity-enhancing communication. \cite{bauer2015} further demonstrate that such uncertainty impacts the real economy, as firms delay capital expenditures during periods of high policy ambiguity. 

The core limitation of market-based measures in Equation \ref{eq:market} is that they reflect the \textit{market's interpretation} of the Fed, not the \textit{Fed's intent}. As noted by \cite{hamilton2009}, futures prices are often muddied by risk premia and liquidity noise. The MPSI functions as a ``clean signal'' by bypassing market sentiment and extracting the Fed’s stance directly from the source text. Thereby revealing the exact information asymmetry that this paper aims to quantify.

\subsection{NLP in Economics and Finance}

\subsubsection{Dictionary-Based Sentiment Analysis}

Early applications of NLP in financial economics relied on predefined word lists. \cite{tetlock2007} uses the Harvard-IV-4 psychosocial dictionary to measure pessimism in news columns, finding that high pessimism predicts lower stock returns. However, \cite{lougmc} critique general-purpose dictionaries, demonstrating that 73\% of 'negative' words in the Harvard-IV lexicon (e.g., 'liability,' 'capital') are context-inappropriate for financial domains.


\begin{table}[htbp]
\centering
\caption{Loughran-McDonald Financial Sentiment Dictionary}
\label{tab:lm_dictionary}
\small
\begin{tabular}{llll}
\toprule
\textbf{Category} & \textbf{N Words} & \textbf{Examples} 
                  & \textbf{Monetary Policy Relevance} \\
\midrule
Negative    & 2,355 & ``litigation,'' ``restated''   
            & Limited — too litigation-focused \\
Positive    & 354   & ``profitable,'' ``efficient''  
            & Limited — earnings-oriented \\
Uncertain   & 297   & ``approximately,'' ``may''     
            & Moderate — captures hedging \\
Litigious   & 904   & ``defendant,'' ``regulation''  
            & Low — not Fed-relevant \\
\midrule
\multicolumn{4}{l}{\footnotesize 
    \textit{Gap:} No hawkish/dovish category. 
    ``Aggressive'' coded negative, not hawkish.} \\
\bottomrule
\end{tabular}
\end{table}
In the use of dictionary based sentiment analysis, \cite{hutto2014} incorporates syntactic heuristics: \textit{Intensifiers:} ``very good'' $>$ ``good''. \textit{Negation:} ``not happy'' $<$ 0. \textit{Contrast:} ``but'' reduces preceding sentiment. \textit{Punctuation:} ``Great!'' $>$ ``Great''

The transition toward domain-specific sentiment analysis, specifically, \cite{apel} were among the first to develop a specialized dictionary to capture 'Hawkish' versus 'Dovish' tones in central bank minutes. This paper builds on their findings, which demonstrate that specialized economic dictionaries significantly outperform general-purpose lexicons in predicting future interest rate paths. Moreover, \cite{correa} introduced a dictionary-based Financial Stability Sentiment (FSS) Index. While their primary focus is on financial stability reports, their methodology is crucial for FOMC research because it distinguishes between "monetary policy sentiment" and "financial stability sentiment." They demonstrate that as financial stability sentiment deteriorates, the predictive power of traditional monetary policy communication shifts, suggesting that a robust sentiment index must account for the dual mandate and systemic risk language.

 These domain mismatches motivate the custom Taylor rule  keyword dictionary developed in Section~\ref{sec:methodology},  where every term is mapped explicitly to an inflation or  output gap component.

\subsubsection{Semantic Analysis and Topic Modeling}

 \citet{HANSEN2016S114} pioneer the application of Latent  Semantic Analysis (LSA) to FOMC minutes, extracting latent  policy themes via Singular Value Decomposition (SVD).  While they successfully link specific topics to  macroeconomic outcomes, their approach cannot directly  quantify the continuous intensity of policy stance---the  gap MPSI addresses. By employing NLP, researchers transform unstructured text—such as central bank statements and regulatory documents—into actionable insights regarding sentiment and future volatility. While they successfully mapped specific themes to macroeconomic variables—finding, their approach could not directly quantify the monetary policy stance. Similarly, \cite{nitoi2023}, fine-tuned a pre-trained BERT model on manually annotated sentences to develop sentiment indicators. However, their model lacks the specific contextual nuances of Fed's communication required for high-accuracy stance detection. 
 
\citet{kahveci2016} compare Fed, ECB, and CBRT communication  using Diction 7 software, but their fixed 10,000-word corpus  is insufficient for evolving central bank discourse and  produces no quantified stance measure.

Moreover, \cite{shapiro2020} propose a novel approach to estimating the FOMC’s implicit inflation target by applying sentiment analysis directly to internal meeting transcripts. Unlike studies that rely on public statements, their study used verbatim discussions to measure the "loss function" of policymakers. Their sentiment index reveals that the FOMC's implicit inflation target was historically lower than the public's 2\% perception. This highlights a critical NLP application: using sentiment as a proxy for unobserved policy preferences rather than just a market predictor. \citet{acosta2015} construct communication shocks as low-cosine-similarity events between consecutive FOMC statements, capturing discontinuities in policy language. \citet{istrefi} extend this to G7 central banks, finding 
international spillovers. Both approaches, however, capture \textit{topic changes} rather than \textit{stance intensity} which is MPSI's core contribution.

\subsubsection{Machine Learning and Transformer Models}
\citet{devlin2019} transformed NLP through bidirectional transformers (BERT) pre-trained on massive text corpora. Unlike static word embeddings, BERT produces contextual representations where a word's meaning depends on its surrounding text (e.g., distinguishing 'bank' as a riverbank versus a financial institution). \citet{araci2019} subsequently developed FinBERT by pre-training the model on financial news (TRC2-financial, Reuters), achieving a sentiment classification accuracy of 97\%, compared to 89\% for the baseline BERT model.

Recent research has begun applying these transformer models to monetary policy analysis. \citet{aruoba} use NLP on Greenbook documents to capture the Fed’s internal information set, allowing them to decompose policy shocks into anticipated and surprise components. Similarly, \citet{piller} employ XLNet transformers to predict market surprises around FOMC announcements, achieving 73\% accuracy in directional forecasts. Furthermore,\citet{gorod2023} develop a deep learning model to detect the impact of FOMC meetings on market emotions, finding that positive sentiment in Fed Chair speeches correlates strongly (correlation $\rho = 0.62$) with short-term equity price increases.

\citet{doh} analyzes of FOMC meeting transcripts from 1976-2019, applying NLP to quantify policymaker sentiment on labor markets, inflation, and financial conditions. They map how committee views evolve and identify implicit reference levels for economic variables. However, their dictionary-based state-space model lacks the contextual understanding of modern transformers and does not produce a unified policy stance index. In contrast, the works \citet{dietz2021} who fine-tuned BERT on European Central Bank statements, achieving $\rho = 0.81$ correlation with policy rate changes. They demonstrates transformer effectiveness for central bank text but leaves open the question of optimal architecture for the Fed's unique communication style.

Further, the pure transformer approaches face four structural limitations for monetary policy analysis \citep{yang2020}:

\begin{enumerate}[label=\roman*)]
    \item \textit{Lack of economic grounding:} BERT learns statistical patterns but ignores Taylor rule structure and dual mandate constraints.
    \item \textit{Black-box nature:} Model predictions are difficult to interpret economically (e.g., which phrases triggered a hawkish classification?).
    \item \textit{Data scarcity:} FinBERT requires thousands of labeled examples. FOMC data are fewer, less than 50 per year. 
    \item \textit{Overfitting risk:} Flexible models may learn spurious correlations in small samples and depends solely on datasets they are trained on.
\end{enumerate}

While the transition from dictionary methods \citep{lougmc} to Transformers \citep{araci2019} has significantly improved sentiment accuracy, a critical gap remains: the disconnect between linguistic context and economic theory. Current deep learning models often treat ``Fed-speak'' as generic financial text, failing to account for the structural constraints of the dual mandate. The MPSI addresses this by introducing a hybrid architecture that anchors 70\% of its signal in Taylor Rule primitives while utilizing 30\% Transformer-based nuance. This approach ensures that the resulting index is not merely a measure of ``market mood,'' but a theoretically-grounded proxy for the Fed's \textit{intended} policy path.

Despite these advancements, these approaches often fail to quantify the specific magnitude of policy stance changes. I address this gap with MPSI, which provides a continuous, automated scoring system specifically designed to measure the intensity of the monetary policy stance. However, MPSI addresses these limitations through optimal  information fusion. The keyword component ($w_K \approx 0.70$)  embeds Taylor rule economics directly through theory-motivated  term lists. FinBERT ($w_F \approx 0.30$) captures contextual  nuance but is disciplined by domain knowledge.  Information-theoretic weighting (Section~\ref{sec:methodology})  optimally fuses both signals based on empirical  signal-to-noise ratios, preventing overfitting while  preserving interpretability.

\subsection{Methodological Landscape and Gap Analysis}
\label{subsec:gap}

The current methodological landscape offers three 
imperfect solutions. Manual coding by expert economists 
\citep{romer2004} achieves high accuracy but is 
time-intensive and non-scalable. Dictionary-based methods 
\citep{lougmc} scale effortlessly but miss context. 
Pure machine learning approaches \citep{araci2019, 
HANSEN2016S114} capture linguistic complexity but lack 
economic grounding and suffer from data scarcity.

Recent attempts to bridge this gap remain incomplete. 
\citet{nitoi2023} apply FinBERT to central bank texts 
without monetary policy fine-tuning, achieving 
correlations below 0.50 with realized policy changes. 
\citet{yang2020} combine dictionaries with sentiment 
scores but employ ad-hoc equal weighting schemes 
lacking theoretical justification. No existing framework 
simultaneously achieves domain expertise, contextual 
understanding, and principled signal fusion --- the gap 
that MPSI addresses.

\subsection{Positioning MPSI in the Literature}
\label{subsec:mpsi_positioning}

I position MPSI along two dimensions: (1) NLP methodology and (2) Economic measurement approach.

\subsubsection{NLP Methodology Comparison}
\label{subsubsec:nlp_comparison}

The hybrid MPSI design improves upon three existing text analysis paradigms, summarized in Table~\ref{tab:nlp_methods_comparison} summarizes the  methodological trade-offs. Pure keyword methods  \citep{lougmc} are computationally efficient but  context-blind: ``not tightening'' is misclassified as  hawkish. Pure transformers \citep{huang} resolve negation  but exhibit higher error variance for template-driven Fed text (Table~\ref{tab:snr_estimates}).  Equal weighting \citep{shapiro2020} is suboptimal unless  $\sigma^2_K = \sigma^2_F$, a condition that does not hold  empirically for Federal Reserve communications.

\begin{table}[h!]
\centering
\caption{Comparison of NLP Methodologies for Monetary Policy Text}
\label{tab:nlp_methods_comparison}
\small
\begin{tabular}{@{}p{3.2cm}p{2.3cm}p{4cm}p{4cm}@{}}
\toprule
\textbf{Method} & \textbf{Weights} & \textbf{Key Strength} & \textbf{Primary Limitation} \\ 
\midrule
\textbf{Pure Keywords} \newline \citep{lougmc} 
& $w_K=1$, $w_F=0$ 
& Fast, interpretable, policy-grounded 
& Ignores context: "not tightening" → hawkish \\
\addlinespace

\textbf{Pure Transformers} \newline \citep{huang} 
& $w_K=0$, $w_F=1$ 
& Captures negation, tone ("patient" vs. "very patient") 
& Fed templates reduce advantage ($\sigma^2_F$ high) \\
\addlinespace

\textbf{Equal Weighting} \newline \citep{shapiro2020} 
& $w_K=w_F=0.5$ 
& Avoids method bias 
& Suboptimal unless $\sigma^2_K = \sigma^2_F$ (rare) \\
\addlinespace

\textbf{MPSI} 
& $w_K=0.70$, $w_F=0.30$ 
& Precision-weighted optimal fusion 
& Requires variance estimation \\
\bottomrule
\end{tabular}
\end{table}

\newpage
\subsubsection{Economic Index Comparison}
\label{subsubsec:index_comparison}
Comparatively, I provided MPSI from five alternative monetary policy measurement approaches, detailed in Table~\ref{tab:index_comparison}.

\begin{table}[h!]
\centering
\caption{MPSI vs. Alternative Monetary Policy Indices}
\label{tab:index_comparison}
\small
\begin{tabular}{@{}p{4cm}p{4.5cm}p{5.5cm}@{}}
\toprule
\textbf{Index} & \textbf{What It Measures} & \textbf{Key Limitation for Forward Guidance} \\ 
\midrule
\textbf{Taylor Rule Residual} \newline $(i_t - i^{\text{Taylor}}_t)$ 
& Realized policy deviations from rule-implied rate 
& Backward-looking: measures outcomes, not communicated intentions \\
\addlinespace

\textbf{Shadow Rate} \newline \citep{wu2016} 
& Effective FFR when zero lower bound binds 
& No textual information: assumes QE $\approx$ negative rates without guidance content \\
\addlinespace

\textbf{Policy Uncertainty} \newline \citep{baker} 
& Aggregate economic uncertainty from news 
& Measures uncertainty \textit{magnitude}, not policy \textit{direction} (hawkish vs. dovish) \\
\addlinespace

\textbf{Market Expectations} \newline Fed funds futures 
& Market-implied $\mathbb{E}[i_{t+k}]$ 
& Contaminated by risk premia; reflects beliefs, not Fed's stated guidance \\
\addlinespace

\textbf{Hansen-McMahon (2016)} \newline \citep{HANSEN2016S114} 
& LSA semantic orientation from FOMC minutes 
& Pure keywords ($w_K=1$), no transformer context, manual dictionary \\
\addlinespace

\textbf{Correa et al. (2017)} 
\citep{correa}
& High-frequency surprise indicator 
& Focuses on announcement shocks, not sustained stance evolution \\
\addlinespace

\textbf{MPSI} 
& Fed's communicated policy stance via hybrid NLP 
& Validated here on one policy cycle; precision-weighted fusion; open and reproducible \\
\bottomrule
\end{tabular}
\end{table}

Table~\ref{tab:index_comparison} reveals a fundamental 
distinction: Taylor rules and shadow rates measure 
\textit{realized} policy stance based on observed outcomes 
($i_t$, $\pi_t$, $y_t$), while MPSI measures \textit{communicated} 
intentions extracted from text. Section~\ref{sec:results} 
documents how closely the two move together.

MPSI advances the closest text-based predecessor 
\citep{HANSEN2016S114} (H-M) in three specific ways:

\begin{enumerate}[label=\roman*)]
    \item \textit{Economic theory:} H-M use atheoretical 
    LSA topics. MPSI keywords map explicitly to Taylor rule 
    components ($\phi_\pi$, $\phi_y$), enabling structural 
    interpretation.
    
    \item \textit{Contextual modeling:} H-M rely on 
    manual dictionaries. MPSI adds FinBERT to resolve negation 
    and conditionality invisible to keyword methods.
    
    \item \textit{Optimal fusion:} H-M use a single 
    method. MPSI weights keywords (70\%) and FinBERT (30\%) via 
    precision weighting, exploiting signal complementarity.
\end{enumerate}

\newpage
MPSI complements rather than replaces existing measures. 
A natural specification for future forecasting work combines all three 
information sources:

\begin{equation}
\Delta i_{t+k} = \alpha + 
\underbrace{\beta_1 \text{MPSI}_t}_{\text{Communication}} + 
\underbrace{\beta_2 (i_t - i^{\text{Taylor}}_t)}_{\text{Discretion}} + 
\underbrace{\beta_3 (\text{Market Exp.}_t - i_t)}_{\text{Market beliefs}} 
+ \epsilon_t
\label{eq:complementarity}
\end{equation}

\begin{figure}[h!]
\centering
\begin{tikzpicture}[scale=1.1]
    \draw[->] (0,0) -- (8,0) node[right] {\small Economic Focus};
    \draw[->] (0,0) -- (0,6) node[above] {\small NLP Sophistication};
    


    \node[draw, rectangle, fill=gray!20, text width=2cm, 
          align=center] 
        at (6.5, 0.6)
        {\scriptsize Shadow Rate \\ \scriptsize (Wu-Xia)};

    \node[draw, rectangle, fill=blue!20, text width=2cm, 
          align=center] 
        at (4.2, 3.8)
        {\scriptsize FinBERT \\ \scriptsize (Huang et al.)};

\node[draw, rectangle, fill=gray!20, text width=2cm, 
      align=center] 
    at (6.5, 3.8)                    
    {\scriptsize Romer--Romer \\ \scriptsize (2004)};

\node[draw, rectangle, fill=blue!10, text width=2cm, 
      align=center] 
    at (6.5, 5.2)                    
    {\scriptsize Bauer--Swanson \\ \scriptsize (2023)};

    \node[draw, rectangle, fill=gray!20, text width=2cm, 
          align=center] 
        at (6.5, 1.6) 
        {\scriptsize Taylor Rule \\ \scriptsize Deviation};

    \node[draw, rectangle, fill=gray!20, text width=2cm, 
          align=center] 
        at (6.5, 2.6) 
        {\scriptsize Market \\ \scriptsize Expectations};

    \node[draw, rectangle, fill=gray!20, text width=2cm, 
          align=center] 
        at (2.0, 1.0) 
        {\scriptsize Hansen-McMahon \\ \scriptsize (LSA)};

    \node[draw, rectangle, fill=yellow!40, thick, 
          text width=2cm, align=center] 
        at (2.0, 5.2) 
        {\textbf{MPSI} \\ \textbf{(This Paper)}};

\draw[->, dashed, thick, red] 
    (2.0, 5.2) -- (5.9, 1.0)
    node[midway, below, sloped,        
         text width=3cm, align=center, font=\tiny] 
    {Combines high NLP \\ with communication focus};

\end{tikzpicture}
\caption{Positioning MPSI in the Methodological Landscape}
\label{fig:mpsi_positioning}
\end{figure}
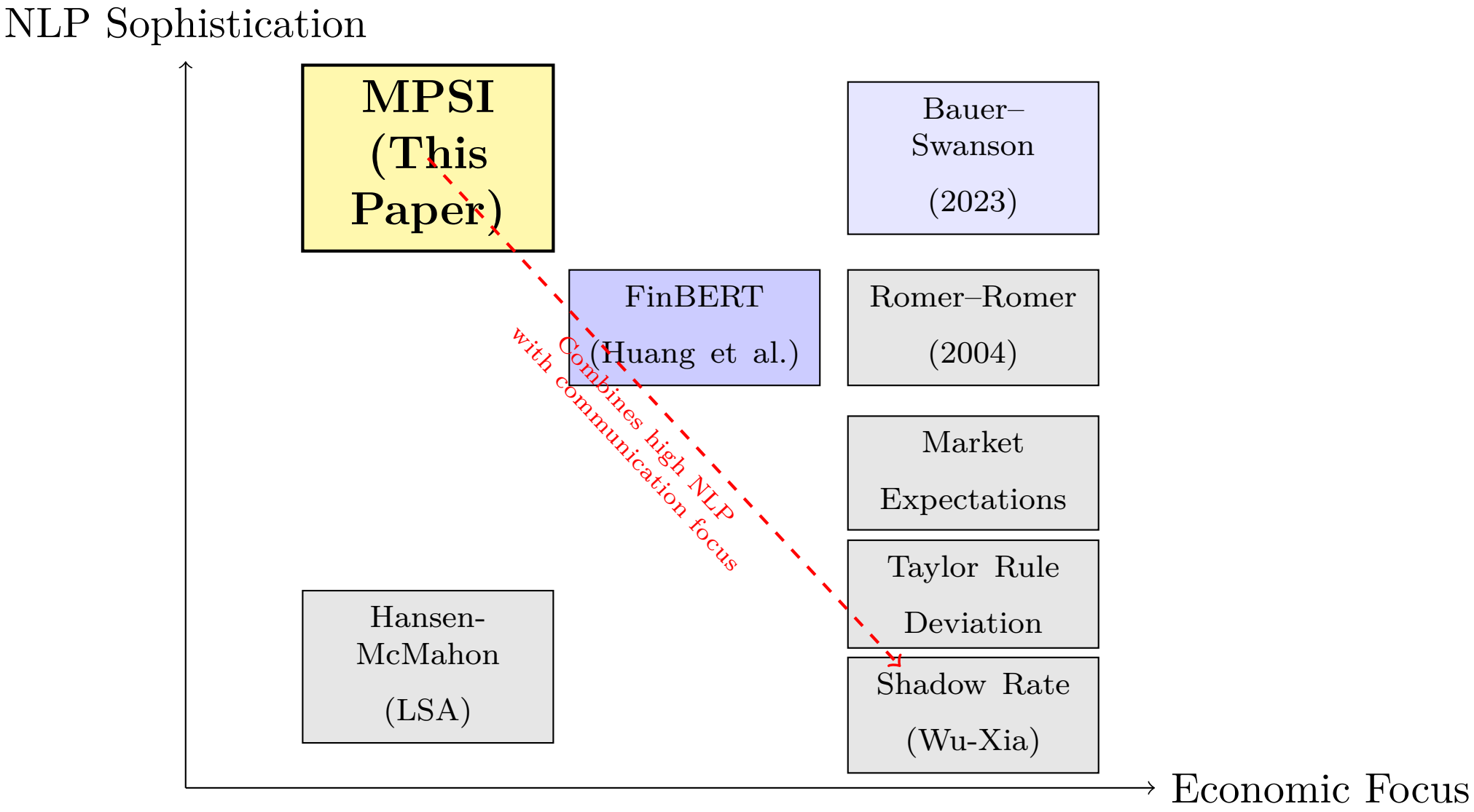

Figure~\ref{fig:mpsi_positioning} positions MPSI in a  two-dimensional space: NLP sophistication (y-axis) and  economic focus (x-axis).

\newpage
\subsection{Contributions}
\label{subsec:contributions}
This paper makes four contributions to fill the identified gaps.

\textit{Contribution 1: A theoretically grounded hybrid framework.}
I develop a dual-signal architecture that maps keywords to Taylor rule
components and combines them with a transformer model. The framework is
designed for institutions with established credibility and mandate clarity.
As \citet{dompreh2026} and \citet{arseneau2022} show, the signal-extraction
assumptions underlying MPSI weaken when institutional authority is constrained
by currency substitution or mandate ambiguity --- an important boundary
condition for cross-country extensions. Unlike atheoretical dictionaries or
generic sentiment models, MPSI phrases target inflation-gap ($\phi_\pi$) and
output-gap ($\phi_y$) language, which makes the index economically
interpretable.

\textit{Contribution 2: Signal fusion by precision weighting.}
Rather than arbitrary 50--50 weighting (e.g., \citealt{shapiro2020}), I derive
the weights from the minimum-variance combination of two noisy signals:
\begin{equation}
w^*_K = \frac{\sigma^{-2}_K}{\sigma^{-2}_K + \sigma^{-2}_F}, \quad w^*_F = \frac{\sigma^{-2}_F}{\sigma^{-2}_K + \sigma^{-2}_F}
\end{equation}
where $\sigma^{-2}_i = 1/\sigma^2_i$ is the precision (inverse variance) of
signal $i$. Because Fed communications use template-driven language
\citep{HANSEN2016S114}, the lexicon is the less noisy signal and receives the
larger weight. The method generalises to any multi-signal fusion problem in
economics.

\textit{Contribution 3: A reproducible validation.}
I validate MPSI against the realised federal funds rate over a full
easing--tightening--easing cycle (2020--2026), for the whole corpus and by
document type, under two rate series and three sample windows, and I report
how the result varies with the weights. All results are regenerated by a
public replication package (Section~\ref{sec:results}).

\textit{Contribution 4: Evidence on domain-specific language models.}
I show that a general-purpose financial sentiment model does not transfer to
monetary policy language, and that training on hand-labelled FOMC sentences
corrects much of the gap. This identifies the component of text-based policy
indices that most needs improvement and provides the basis for the next
version of MPSI.

In addition, I formalise central bank communication as Bayesian information
revelation and derive conditions under which clearer communication improves
allocative efficiency (Section~\ref{sec:theoretical}). In plain terms: when
the Fed is easy to understand, uncertainty about future rates is lower. An
empirical test of this welfare channel is left for future work.

Finally, while this study is scoped to the Federal Reserve, the hybrid
architecture generalises to any central bank operating within a credible
mandate framework.

\section{Theoretical Framework}
\label{sec:theoretical}
\subsection{Central Bank Objective Function}

\subsubsection{The Dual Mandate}

The Fed operates under a congressionally mandated dual objective (Federal Reserve Act, 1977), thus, Price Stability and Maximum Employment. I formalize the Fed's loss function following \citep{clarida2000, woodford2003}:

\begin{equation}
\boxed{\mathcal{L}_t = \mathbb{E}_t \sum_{s=0}^{\infty} \beta^s \left[ (\pi_{t+s} - \pi^*)^2 + \lambda (y_{t+s} - y^*_{t+s})^2 + \nu (i_{t+s} - i_{t+s-1})^2 \right]}
\label{eq:loss_function}
\end{equation}

where,
\begin{enumerate}[label=\roman*)]
    \item $\pi_t$ = inflation rate at time $t$
    \item $\pi^* = 2\%$ = Fed's inflation target
    \item $y_t$ = output (log GDP)
    \item $y^*_t$ = potential output (natural rate)
    \item $(y_t - y^*_t)$ = output gap (unemployment via Okun's law)
    \item $i_t$ = nominal interest rate (Federal Funds Rate)
    \item $\beta$ = discount factor ($\beta \approx 0.99$)
    \item $\lambda$ = weight on output stabilization ($\lambda \approx 0.5$)
    \item $\nu$ = interest rate smoothing parameter ($\nu \approx 0.1$)
\end{enumerate}

\paragraph{}

From the Equation~\ref{eq:loss_function}, the first term  ($\pi_{t+s} - \pi^*)^2$ penalizes squared inflation deviations from 2\% target (symmetric around target). While, the second term $\lambda (y_{t+s} - y^*_{t+s})^2$ penalizes output gap (unemployment above natural rate via Okun's law). The third term $\nu (i_{t+s} - i_{t+s-1})^2$ penalizes large rate changes (Fed prefers gradual 25bp adjustments to 100bp shocks). Furthermore, the Equation~\ref{eq:loss_function} is the second-order approximation to household welfare in New Keynesian models with sticky prices \citep{woodford2003}. The parameters $\lambda$ and $\nu$ can be derived from deeper structural primitives (price rigidity, labor supply elasticity), but this paper treats them as reduced-form preferences consistent with FOMC behavior.


\subsubsection{Policy Reaction Function}

The Fed's optimal policy response follows the Taylor rule  \citep{taylor1993}:

\begin{equation}
\boxed{i_t = r^* + \pi_t + \phi_\pi (\pi_t - \pi^*) + \phi_y (y_t - y^*_t)}
\label{eq:taylor_rule}
\end{equation}

I provided the expanded form as:

\begin{equation}
i_t = \underbrace{r^*}_{\substack{\text{neutral} \\ \text{rate}}} + \underbrace{\pi_t}_{\substack{\text{Fisher} \\ \text{effect}}} + \underbrace{\phi_\pi (\pi_t - \pi^*)}_{\text{inflation response}} + \underbrace{\phi_y (y_t - y^*_t)}_{\substack{\text{output gap} \\ \text{response}}}
\end{equation}

where, $r^* \approx 2\%$ = equilibrium real interest rate, $\phi_\pi = 1.5$ = inflation response coefficient (Taylor principle: $\phi_\pi > 1$), and $\phi_y = 0.5$ = output gap response coefficient

For dynamic stability, the Taylor principle requires $\phi_\pi > 1$, ensuring the Fed raises nominal rates more than one-for-one with inflation deviations, thereby increasing real rates and stabilizing inflation expectations \citep{woodford2003}. For instance, if inflation rises 1\% above target:
\begin{equation}
\Delta i_t = 1.5 \times 1\% = 1.5\%
\end{equation}
Real rate increases by $1.5\% - 1\% = 0.5\%$, which represents a tightening policy.

When there is an inflation shock, the policy response thrives on the fact that if inflation rises from 2\% to 3\% (1pp above target) with no output gap change:
\begin{align*}
\Delta i_t &= \phi_\pi \times 1\% = 1.5\% \\
\Delta r_t &= \Delta i_t - \Delta \pi_t = 1.5\% - 1\% = 0.5\%
\end{align*}
The real rate increases by 50bp, tightening financial conditions and cooling demand.

\subsubsection{Forward Guidance and Communication}

Modern monetary policy incorporates state-dependent forward guidance \cite{eggertsson2003}. This paper extends the loss function to include a communication objective:
\begin{equation}
\mathcal{L}_t = \mathbb{E}_t \sum_{s=0}^{\infty} \beta^s \left[ (\pi_{t+s} - \pi^*)^2 + \lambda (y_{t+s} - y^*_{t+s})^2 \right] + \psi \cdot \mathbb{E}_t \sum_{s=1}^{H} \beta^s \left( i^e_{t+s} - i^g_{t+s} \right)^2
\label{eq:loss_with_comm}
\end{equation}

where, $i^e_{t+s}$ denotes market's expected future rate at horizon 
          $s$ (extracted from Treasury yields and Eurodollar futures), $i^g_{t+s}$ denotes Fed's communicated guidance on future rate 
          path (extracted via MPSI), $\psi > 0$ represents weight on communication credibility 
          (cost of expectation misalignment), $H \in [6, 24]$ refers to forward guidance horizon in months 
          (typically 1--2 years)

The Fed thus minimizes both traditional mandate losses 
(inflation, unemployment) and the expectation gap 
$(i^e_{t+s} - i^g_{t+s})^2$. Large discrepancies signal 
one of three transmission frictions:

\begin{enumerate}[label=\roman*)]
\label{list:frictions}
    \item \textbf{Miscommunication} --- a \textit{semantic barrier}: 
          markets lose the translation key to Fed vocabulary, 
          misreading intended signals.
    \item \textbf{Credibility loss} --- a \textit{reputational barrier}: 
          markets doubt the Fed's willingness or ability to 
          follow through on stated commitments.
    \item \textbf{Information asymmetry (IA)} --- an \textit{observational 
          barrier}: the Fed observes non-public data (e.g., 
          emerging productivity shifts) not yet visible to markets.
\end{enumerate}

\begin{remark}
\label{rem:mpsi_role}
MPSI quantifies $i^g_t$ by extracting signals from textual 
communications. When MPSI shifts (e.g., from dovish $-20$ 
to hawkish $+15$), it reveals changes in forward guidance, 
enabling markets to update $i^e_t$ accordingly. 
Minimizing $(i^e_t - i^g_t)^2$ therefore requires MPSI 
to accurately transmit Fed intentions --- the validation 
tests in Section~\ref{sec:results} directly assess 
whether this transmission holds empirically.
\end{remark}

\subsection{Economic Intuition of the Loss Function}

While Equations \ref{eq:loss_function} and \ref{eq:loss_with_comm} provide the mathematical structure for policy optimization, they effectively represent the Fed’s attempt to minimize \textit{aggregate economic anxiety}. The components of these functions can be interpreted through the lens of real-world stability:

\begin{itemize}
    \item \textbf{The Inflation and Output Terms} $(\pi_t \text{ and } y_t)$ represent the Fed’s ``Actuals''---the tangible metrics of the cost of living and job security. The squared penalty reflects a non-linear aversion to extremes; as deviations grow, the social and economic costs of planning for the future increase exponentially.
    
    \item \textbf{The Smoothing Term} $(\nu)$ acts as a ``No-Whiplash'' constraint. It ensures that policy shifts are gradual enough for households and businesses to adjust long-term financial plans (such as mortgages or capital investments) without triggering systemic market panic.
    
    \item \textbf{The Communication Gap} $(i_e - i_g)$ in \ref{eq:loss_with_comm} represents the \textbf{``Credibility Tax.''} In a modern economy, the Fed’s voice is as powerful as its actions. A widening gap suggests a misalignment between the ``pilot and the passengers.'' This discrepancy typically signals one of three frictions in \ref{list:frictions}
   \end{itemize}
By minimizing \ref{eq:loss_with_comm} objective function, the Fed aims to transform market ``guessing'' into ``planning,'' thereby reducing the volatility inherent in expectations-driven economies.


\begin{intuition}{The Taylor Principle}
The requirement that $\phi_\pi > 1$ acts as the Fed's ``cooling mechanism.'' If inflation rises by 1\%, the Fed must raise nominal rates by more than 1\% (e.g., 1.5\%) to ensure the \textit{real} cost of borrowing actually increases. Without this ``more-than-one-for-one'' response, borrowing would effectively become cheaper as inflation rises, fueling a self-fulfilling spiral. By maintaining this friction, the Fed ensures that a heating economy is met with genuine resistance rather than accidental stimulus.
\end{intuition}

\subsection{MPSI with Theoretical Foundation}

\subsubsection{MPSI as a Revealed Preference Signal}

This paper model Fed communication $D_t$ (FOMC statements, speeches, meeting minutes) as revealing the Fed's private information about optimal future policy:

\begin{equation}
D_t \sim \mathcal{F}(\theta_t, \Omega_t)
\label{eq:comm_process}
\end{equation}

where $\theta_t \in \mathbb{R}$ denotes Fed's latent policy stance (positive = hawkish, negative = dovish) and $\Omega_t$ denotes Fed's information set including: 
\begin{itemize}
        \item Staff forecasts: $\mathbb{E}_{\text{Fed},t}[\pi_{t+k}]$, $\mathbb{E}_{\text{Fed},t}[u_{t+k}]$ for $k \in [1,8]$ quarters
        \item Real-time data: Current inflation $\pi_t$, unemployment $u_t$, financial conditions
        \item Unpublished surveys: Regional Fed reports, business sentiment
    \end{itemize}
\begin{enumerate}[label=\roman*)]
    \item $\theta_t \in \mathbb{R}$ = Fed's latent policy stance (positive = hawkish, negative = dovish)
    \item $\Omega_t$ = Fed's information set including:
    \begin{itemize}
        \item Staff forecasts: $\mathbb{E}_{\text{Fed},t}[\pi_{t+k}]$, $\mathbb{E}_{\text{Fed},t}[u_{t+k}]$ for $k \in [1,8]$ quarters
        \item Real-time data: Current inflation $\pi_t$, unemployment $u_t$, financial conditions
        \item Unpublished surveys: Regional Fed reports, business sentiment
    \end{itemize}
    \item $\mathcal{F}(\cdot)$ = Communication production function mapping stance + information to text
\end{enumerate}

\label{assume:non_random}
The Fed communication reflects optimization of the loss function (Equation~\ref{eq:loss_function}):

\begin{equation}
\theta_t = \arg\min_{\theta} \, \mathbb{E}_t[\mathcal{L}_t \mid \Omega_t]
\label{eq:stance_optimization}
\end{equation}

That is, the Fed's communicated stance $\theta_t$ is the optimal policy choice conditional on their superior information set $\Omega_t \supset \mathcal{I}_t^{\text{public}}$. This assumption is violated if:
\begin{enumerate}[label=(\roman*)]
    \item Communication is purely ceremonial (no information content)
    \item Internal FOMC disagreement prevents coherent messaging
    \item Strategic ambiguity dominates (Fed deliberately confuses markets)
\end{enumerate}

\label{def:mpsi_estimator}
MPSI extracts a noisy signal of the Fed's latent policy stance:
\begin{equation}
\boxed{\text{MPSI}_t = \hat{\theta}_t + \epsilon_t}
\label{eq:mpsi_estimator}
\end{equation}

Equation \ref{eq:mpsi_estimator} treats the Fed not just as a policy-maker, but as a ``guide'' with a superior view of the economic horizon ($\Omega_t$). The MPSI acts as a translation layer. If the Fed sees an inflationary ``storm'' coming before it appears in public GDP reports, they will adjust their tone. The MPSI captures this shift in ``atmospheric pressure'' before the actual rain (interest rate hikes) begins. The question for validation is then whether the index reflects that shift in the Fed's language.

where $\hat{\theta}_t$ is estimated via hybrid NLP (70\% Taylor rule keywords + 30\% FinBERT) and $\epsilon_t$ captures measurement error from: Linguistic ambiguity: Metaphors, hedging language (``considerable time''), rhetorical devices. Model limitations: Keyword dictionary incompleteness, FinBERT 512-token context window truncation.  Strategic obfuscation: Fed may deliberately use vague language to retain flexibility \citep{blinder2008communication}

\begin{enumerate}[label=\roman*)]
    \item Linguistic ambiguity: Metaphors, hedging language (``considerable time''), rhetorical devices
    \item Model limitations: Keyword dictionary incompleteness, FinBERT 512-token context window truncation
    \item Strategic obfuscation: Fed may deliberately use vague language to retain flexibility \citep{blinder2008communication}
\end{enumerate}

Whether $\text{Var}(\epsilon_t) < \text{Var}(\theta_t)$ (signal dominates noise) can be assessed in several ways. This version reports the first step, co-movement with the realised policy rate (Section~\ref{sec:results}); the following tests are left for future work:
\begin{enumerate}[label=\roman*)]
    \item By using Granger causality to ask the question, does MPSI$_t$ predict $\Delta i_{t+k}$ controlling for public macro data? 
    \item Also, using Event studies, to ask if asset prices react to MPSI surprises on FOMC announcement days? 
    \item Adopting Benchmark comparison, thus, does MPSI outperform alternative text measures in forecasting accuracy? 
\end{enumerate}

\subsubsection{Mapping MPSI to Taylor Rule Components}

I decompose the Taylor rule to show how MPSI relates to policy drivers:

i) Rewrite Taylor rule in expectational form:
\begin{equation}
i_t = r^* + E_t[\pi_{t+k}] + \phi_\pi \left( E_t[\pi_{t+k}] - \pi^* \right) + \phi_y E_t[y_{t+k} - y^*_{t+k}]
\end{equation}

ii) Fed communication reveals these expectations. Thus, the
\begin{align}
\theta_t^{\pi} &= \phi_\pi \left( E_t[\pi_{t+k}] - \pi^* \right) \quad \text{(inflation stance)} \\
\theta_t^{y} &= \phi_y E_t[y_{t+k} - y^*_{t+k}] \quad \text{(output stance)}
\end{align}

iii) MPSI captures the total policy stance:
\begin{equation}
\text{MPSI}_t = f(\theta_t^{\pi}, \theta_t^{y})
\end{equation}

I then derive a linear approximation of the Fed's objective policy:
\begin{equation}
\text{MPSI}_t \approx \alpha_\pi \theta_t^{\pi} + \alpha_y \theta_t^{y}
\label{eq:mpsi_linear}
\end{equation}

where $\alpha_\pi, \alpha_y$ are weights learned from data.


\label{rem:alpha_weights}
The question one tend to ask is, \textbf{Why do these weights $\alpha_\pi, \alpha_y$ differ?} $\alpha_\pi, \alpha_y$ They reflect two factors:
\begin{enumerate}[label=\roman*)]
    \item \textbf{Economic priority}: How much does Fed emphasize inflation vs. employment? (Related to $\lambda$ in loss function)
    \item \textbf{Linguistic salience}: How frequently do inflation/unemployment concerns appear in text? (Measured by keyword frequency)
\end{enumerate}

The Taylor rule coefficients $\phi_\pi = 1.5 > \phi_y = 0.5$ suggest that the Fed should communicate more about inflation than about unemployment, so that $\alpha_\pi > \alpha_y$. Estimating this ratio from a decomposed index is left for future work.

\noindent \textbf{Practical Intuition: The Fed’s ``Vocabulary Budget''} \\
A ratio above one would mean that the Fed dedicates more of its language to inflation than to the labor market. This would reflect the Fed's \textit{Linguistic Salience}: because inflation expectations are self-fulfilling, the Fed must use a larger ``vocabulary budget'' to anchor them. In plain terms, if the Taylor Rule is the Fed’s \textit{action plan}, the MPSI is their \textit{megaphone}---and they use that megaphone most loudly to shout down inflationary threats.


In summary, the MPSI is not merely a reflection of sentiment; it is a structural representation of the Fed's strategic prioritization. By mapping textual salience back to the Taylor Rule, we can observe the Fed's ``revealed preference'' in real-time—allowing us to see whether they are pivoting their focus toward price stability or maximum employment before the first interest rate change is ever announced.

\begin{proposition}
\label{prop:mpsi_taylor}
If the Federal Reserve follows a Taylor-type rule and 
communicates truthfully, then MPSI contains information 
about future policy changes:
\begin{equation}
\mathbb{E}[\Delta i_{t,t+k} \mid \text{MPSI}_t, \mathcal{I}_t] 
= \gamma_0 + \gamma_1 \cdot \text{MPSI}_t, \quad \gamma_1 > 0
\end{equation}
\end{proposition}

\begin{proof}
See Appendix~\ref{app:proof_prop1}.
\end{proof}

Equation~\ref{eq:mpsi_estimator} suggests that the MPSI acts as a ``leading indicator'' because the Fed possesses a superior vantage point ($\Omega_t$) on the economic horizon. If the Fed observes inflationary pressures building before they manifest in public data, they will adjust their communication stance today. Therefore, a positive $\gamma_1$ implies that the MPSI is not merely reacting to the present, but is successfully decoding the Fed's internal ``weather map'' for the next 6 to 24 months. For the public, this means the MPSI provides a window into future borrowing costs before the Fed officially acts.

\subsection{Welfare Implications}

\subsubsection{Optimal Communication Policy}

One important  question about the MPSI is that: Should the Fed communicate hawkishly/dovishly relative to current economic conditions?

Following \cite{campbell2012}, this paper distinguish two types of forward guidance:

\begin{enumerate}[label=\roman*)]
    \item \textbf{Delphic guidance} (forecast-based):
    \begin{quote}
        ``The Committee anticipates that economic conditions will warrant exceptionally low levels of the federal funds rate through mid-2013.'' --- FOMC Statement, August 2011
    \end{quote}
    
    This Communicates the Fed's \textit{forecast} that weakness will persist. Here, MPSI reflects $\mathbb{E}_t[\pi_{t+k}]$ and $\mathbb{E}_t[y_{t+k}]$.
    
    \item \textbf{Odyssean guidance} (commitment-based):
    \begin{quote}
        ``The Committee decided to keep the target range at 0 to $\frac{1}{4}$ percent and anticipates that this target range will be appropriate at least through 2024.'' --- FOMC Statement, March 2020
    \end{quote}
    
    This Communicates a \textit{commitment} to keep rates low even if conditions improve sooner. In this case, MPSI reflects a policy rule change, not just forecasts.
\end{enumerate}

\subsubsection{Welfare Trade-off}

The Fed faces a trade-off between traditional mandate objectives and communication credibility:

\begin{equation}
W_t = \underbrace{-\mathbb{E}[(\pi_t - \pi^*)^2]}_{\text{Inflation loss}} \underbrace{- \lambda \mathbb{E}[(y_t - y^*)^2]}_{\text{Output loss}} + \underbrace{\psi \cdot \text{Credibility}(\text{MPSI}_t)}_{\text{Communication benefit}}
\label{eq:welfare}
\end{equation}

where credibility gains arise from, \textit{first}, anchoring inflation expectations, thus a clearer guidance prevents de-anchoring during shocks, \textit{second}, Reducing uncertainty: Lower policy unpredictability leads to lower precautionary savings leads to higher consumption, \textit{third}, lowering risk premia: Investors demand smaller compensation for policy uncertainty resulting in lower borrowing costs.

In this instance, MPSI measures whether communication successfully shifts expectations without creating confusion. Thus, high MPSI volatility signals inconsistency.

\subsubsection{Market Efficiency Gains}

This paper formalize the Information Asymmetry (IA) reduction mechanism:

\label{def:info_asymmetry}
At time t, I define the IA as the variance gap between market and Fed forecasts:
\begin{equation}
\text{IA}_t = \text{Var}_{\text{market}}[i_{t+k}] - \text{Var}_{\text{Fed}}[i_{t+k}]
\end{equation}

\begin{proposition}[Welfare-Improving Communication]
\label{prop:welfare}
If MPSI$_t$ reduces $\text{IA}_t$ by improving market forecasts, then social welfare increases via three (3) strands, \textit{i} Lower term premia in Treasury yields. \textit{ii} More efficient capital allocation (reduced uncertainty → better investment timing). \textit{iii} Reduced financial market volatility around FOMC announcements

\end{proposition}

The proposed mechanism evaluates the 10-year Treasury yield decomposition:
\begin{equation}
r_{10y,t} = r^*_t + \mathbb{E}_t[\bar{\pi}_{t,10y}] + \underbrace{\text{Term Premium}_t}_{\text{decreases with Fed clarity}}
\end{equation}

The transmission mechanism follows a clear path: a more precise MPSI reduces $\text{IA}_{t}$, which compresses the term premium over time. This reduction ultimately translates into lower borrowing costs and an overall improvement in social welfare.

\subsection{Optimal Hybrid Sentiment Aggregation}
\label{subsec:hybrid_theory}

\subsubsection{Signal Extraction Problem}

The Fed's communication contains two information channels:
\begin{enumerate}[label=\roman*)]
    \item Policy-specific language ($\Phi_{\text{policy}}$):
    Explicit terms like ``raise rates,'' ``tighten,'' ``accommodation''
    
    \item Economic sentiment ($\Phi_{\text{sentiment}}$):
    Overall tone about economic outlook and risks
\end{enumerate}

I model the Fed text $T_t$ as a noisy combination:
\begin{equation}
T_t = \alpha \cdot \Phi_{\text{policy}}(T_t) + \beta \cdot \Phi_{\text{sentiment}}(T_t) + \epsilon_t
\end{equation}

\subsubsection{Optimal Weighting via Precision-Based Fusion}
The focus here is to achieve a variance minimizing hybrid signal.

\begin{proposition}[Variance-Minimizing Hybrid Signal]
\label{prop:hybrid_weights}
Let $S_K = \theta_t + \epsilon_K$ and $S_F = \theta_t + \epsilon_F$ 
with $\text{Cov}(\epsilon_K, \epsilon_F) = 0$. The minimum-variance 
unbiased estimator assigns weights:
\begin{equation}
w^*_K = \frac{\sigma^2_F}{\sigma^2_K + \sigma^2_F} \approx 0.70, 
\qquad
w^*_F = \frac{\sigma^2_K}{\sigma^2_K + \sigma^2_F} \approx 0.30
\end{equation}
yielding $\text{Var}(\hat{\theta}_t - \theta_t) = 
\frac{\sigma^2_K \sigma^2_F}{\sigma^2_K + \sigma^2_F} 
< \min\{\sigma^2_K, \sigma^2_F\}$.
\end{proposition}

\begin{proof}
See Appendix~\ref{app:proof_prop2}.
\end{proof}

\begin{proposition}[Variance-Minimizing Hybrid Signal]
\label{prop:hybrid_weights_b}
Thus, let:
\begin{itemize}
    \item $S_K$ = keyword-based signal with measurement error variance $\sigma^2_K$
    \item $S_F$ = FinBERT-based signal with measurement error variance $\sigma^2_F$
    \item True policy stance $\theta_t$ such that $S_K = \theta_t + \epsilon_K$, $S_F = \theta_t + \epsilon_F$
\end{itemize}
\end{proposition}
If measurement errors are uncorrelated ($\text{Cov}(\epsilon_K, \epsilon_F) = 0$), the minimum-variance unbiased estimator is:

\begin{equation}
\boxed{\hat{\theta}_t = w^*_K \cdot S_K + w^*_F \cdot S_F}
\end{equation}

where optimal weights are inversely proportional to error variances:

\begin{equation}
w^*_K = \frac{\sigma^2_F}{\sigma^2_K + \sigma^2_F}, \quad 
w^*_F = \frac{\sigma^2_K}{\sigma^2_K + \sigma^2_F}
\end{equation}

This reduces estimation variance:
\begin{equation}
\text{Var}(\hat{\theta}_t - \theta_t) = \frac{\sigma^2_K \cdot \sigma^2_F}{\sigma^2_K + \sigma^2_F} 
< \min\{\sigma^2_K, \sigma^2_F\}
\end{equation}

This paper demonstrates a proof of the hybrid estimator's error, thus a variable that I have to proof to minimize.

The hybrid estimator's error is:
\begin{equation}
\hat{\theta}_t - \theta_t = w_K \epsilon_K + w_F \epsilon_F
\end{equation}

Its variance (using uncorrelated errors):
\begin{align}
\text{Var}(\hat{\theta}_t - \theta_t) 
&= w_K^2 \sigma^2_K + w_F^2 \sigma^2_F \\
&= w_K^2 \sigma^2_K + (1-w_K)^2 \sigma^2_F \quad \text{(since $w_F = 1 - w_K$)}
\end{align}

Minimizing with respect to $w_K$:
\begin{equation}
\frac{\partial}{\partial w_K} = 2w_K \sigma^2_K - 2(1-w_K) \sigma^2_F = 0
\end{equation}

Solving:
\begin{equation}
w_K \sigma^2_K = (1-w_K) \sigma^2_F 
\implies w_K (\sigma^2_K + \sigma^2_F) = \sigma^2_F
\implies w^*_K = \frac{\sigma^2_F}{\sigma^2_K + \sigma^2_F}
\end{equation}

Substituting these optimal weights back into the variance equation proves that the hybrid signal is strictly more accurate than either individual component—a result of the harmonic mean property of precision-based fusion.

The proof in Equation \ref{eq:hybrid_variance} demonstrates that the MPSI is more than the sum of its parts. By weight-averaging the literal ``Keyword'' signal (which tracks explicit policy jargon) with the ``FinBERT'' signal (which captures overall economic sentiment), we filter out the idiosyncratic noise inherent in each method. Mathematically, this ``Precision-Based Fusion'' ensures that the hybrid MPSI is always a more reliable guide to Fed policy than any single-model approach. For the investor, this means the MPSI provides a stabilized view that is neither too reactive to single words nor too swayed by general market mood.

\begin{equation}
\label{eq:hybrid_variance}
\text{Var}(\hat{\theta}_t - \theta_t) = 
\frac{\sigma^2_K \cdot \sigma^2_F}{\sigma^2_K + \sigma^2_F}
\end{equation}

\begin{equation}
\label{eq:empirical_weights}
\hat{w}^*_K = \frac{\hat{\sigma}^2_F}{\hat{\sigma}^2_K + \hat{\sigma}^2_F}
\end{equation}

\subsubsection{Relation to Signal-to-Noise Ratios (SNRs)}
The signal to noise ratios is critical since I have to measure what latent words or factors can be used to predict the outcome of the Feds policy. In this paper, I define signal-to-noise ratios:
\begin{equation}
\text{SNR}_K = \frac{\text{Var}(\theta_t)}{\sigma^2_K}, \quad 
\text{SNR}_F = \frac{\text{Var}(\theta_t)}{\sigma^2_F}
\end{equation}

Then optimal weights simplify to:
\begin{equation}
w^*_K = \frac{\text{SNR}_K}{\text{SNR}_K + \text{SNR}_F}
\end{equation}

 The implication here is that, components with higher precision (lower noise) receive higher weight. I leveraged on this yardstick to compare the MPSI outcome.

\subsubsection{Empirical Estimation}

I estimate the error variances from regressions of the federal funds rate
(FFR) on each component separately:

\begin{enumerate}[label=\roman*)]
    \item Regress the FFR on the keyword score alone:
    \begin{equation}
    i_t = \alpha + \beta_K S_{K,t} + \epsilon_{K,t}
    \end{equation}
    and compute $\hat{\sigma}^2_K = \frac{1}{T}\sum_{t=1}^T \hat{\epsilon}_{K,t}^2$.

    \item Regress the FFR on the FinBERT score alone:
    \begin{equation}
    i_t = \alpha + \beta_F S_{F,t} + \epsilon_{F,t}
    \end{equation}
    and compute $\hat{\sigma}^2_F = \frac{1}{T}\sum_{t=1}^T \hat{\epsilon}_{F,t}^2$.

    \item Calculate the weights:
    \begin{equation}
    \hat{w}^*_K = \frac{\hat{\sigma}^2_F}{\hat{\sigma}^2_K + \hat{\sigma}^2_F}
    \end{equation}
\end{enumerate}

On the 47-month main sample this gives $\hat{\sigma}^2_K = 2.17$ and
$\hat{\sigma}^2_F = 4.12$, so $\hat{w}^*_K = 0.66$ and $\hat{w}^*_F = 0.34$
(Table~\ref{tab:snr_estimates}). The index uses the rounded values
$w_K = 0.70$ and $w_F = 0.30$.

The estimation in Equation~\ref{eq:empirical_weights} serves as a formal
sound check. By comparing how closely each signal follows the actual policy
rate, it determines which ``antenna'' is more reliable. The result is that
the literal policy language (keywords) is the more precise signal of the
Fed's stance and receives about twice the weight of the language model.

\section{Methodology}
\label{sec:methodology}
\subsection{Overview}

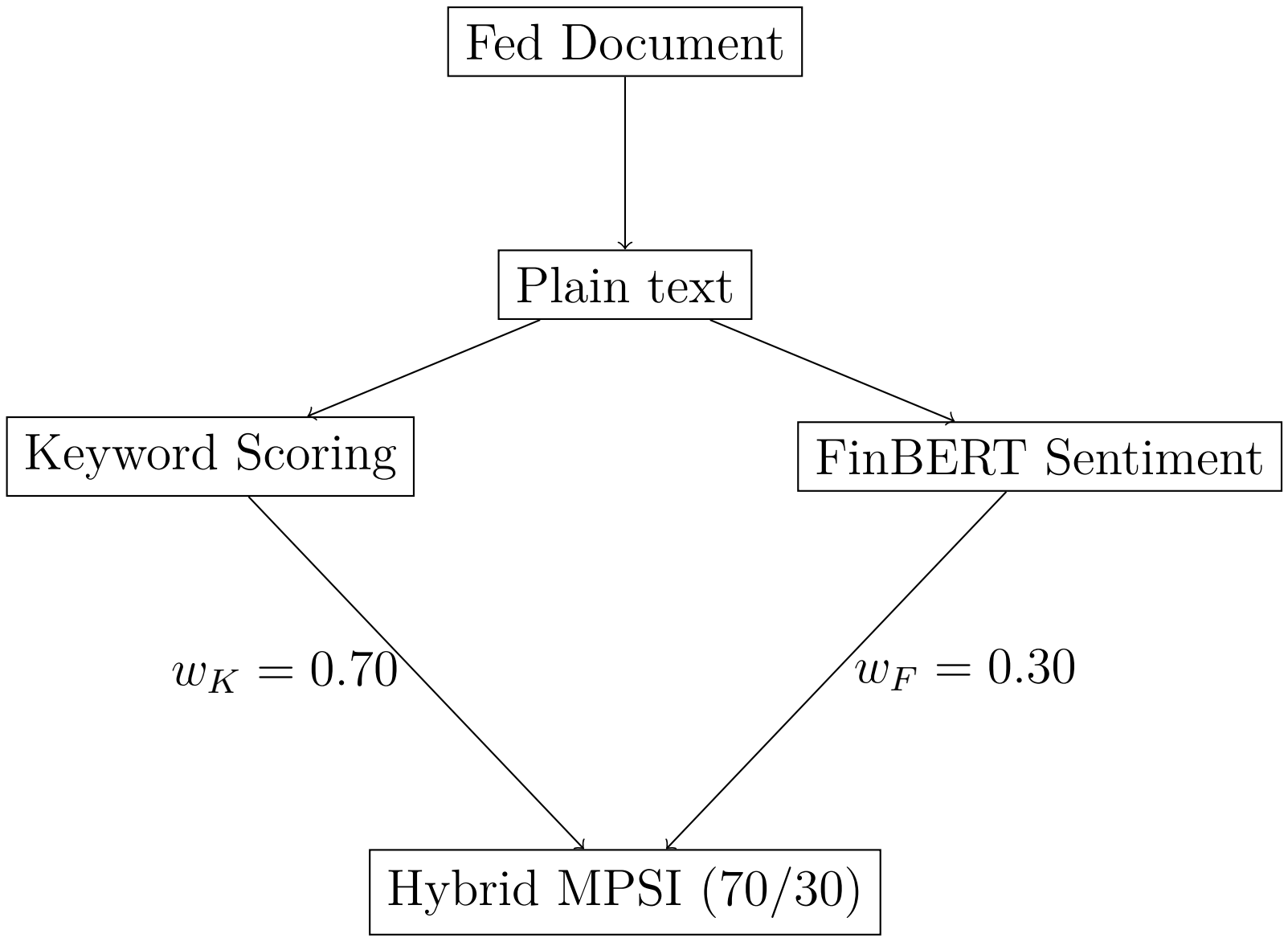
\begin{figure}[h!]
\centering
\begin{tikzpicture}[node distance=2cm]
\node (text) [rectangle, draw] {Fed Document};
\node (preprocess) [rectangle, draw, below of=text] {Plain text};
\node (keyword) [rectangle, draw, below left of=preprocess, xshift=-2cm] {Keyword Scoring};
\node (finbert) [rectangle, draw, below right of=preprocess, xshift=2cm] {FinBERT Sentiment};
\node (hybrid) [rectangle, draw, below of=preprocess, yshift=-3cm] {Hybrid MPSI (70/30)};

\draw[->] (text) -- (preprocess);
\draw[->] (preprocess) -- (keyword);
\draw[->] (preprocess) -- (finbert);
\draw[->] (keyword) -- node[left] {$w_K=0.70$} (hybrid);
\draw[->] (finbert) -- node[right] {$w_F=0.30$} (hybrid);
\end{tikzpicture}
\caption{MPSI Construction Pipeline}
\label{fig:mpsi_pipeline}
\end{figure}

I construct the MPSI with a hybrid dual-signal architecture that combines two
complementary components: a policy-specific keyword scorer ($w_K = 0.70$)
that captures explicit stance through a Taylor-rule-grounded lexicon, and the
FinBERT language model ($w_F = 0.30$), which adds a reading of tone. The
construction pipeline is illustrated in Figure~\ref{fig:mpsi_pipeline}.

\begin{enumerate}[label=\roman*)]
    \item Keyword-based component: a domain-specific lexicon mapping the
    Fed's expressions to Taylor rule policy responses. For example,
    \textit{hawkish (tightening bias):} ``restrictive policy,'' ``elevated
    inflation,'' ``inflation risks''; \textit{dovish (easing bias):}
    ``accommodative,'' ``subdued inflation,'' ``downside risks.'' This
    component embeds monetary policy theory directly into the measurement,
    which makes the index economically interpretable.

    \item Transformer-based component: FinBERT \citep{araci2019}, a BERT
    model pre-trained on financial text, applied to overlapping passages of
    each document. The published index uses the publicly available model
    without further training, so that every score can be regenerated by any
    reader. Section~\ref{subsec:classifier} evaluates this choice and
    reports the gain from training the model on Federal Reserve sentences.
\end{enumerate}

The hybrid design follows the information revelation framework of
Section~\ref{sec:theoretical}. Following
Proposition~\ref{prop:hybrid_weights}, when the Fed communicates policy
stance $\theta$ through two noisy signals:
\begin{align}
S_K &= \theta + \epsilon_K \quad \text{(keyword signal)} \\
S_F &= \theta + \epsilon_F \quad \text{(FinBERT signal)}
\end{align}
the minimum-variance unbiased estimator is the precision-weighted average:
\begin{equation}
\hat{\theta}_{\text{MPSI}} = w^*_K S_K + w^*_F S_F, \qquad
w^*_K = \frac{\sigma^{-2}_K}{\sigma^{-2}_K + \sigma^{-2}_F}, \quad
w^*_F = \frac{\sigma^{-2}_F}{\sigma^{-2}_K + \sigma^{-2}_F}
\end{equation}
where $\sigma^{-2}_i = 1/\sigma^2_i$ is the precision of signal $i$. This
weighting minimises the estimation error
$\mathbb{E}[(\hat{\theta} - \theta)^2]$.

\paragraph{Why keywords receive the larger weight for Federal Reserve text.}
Three structural features of Fed communication explain why the keyword
signal is the more precise one:

\begin{enumerate}[label=\roman*)]
    \item Template-driven language: FOMC statements reuse standardised
    phrases from one meeting to the next \citep{HANSEN2016S114}, which
    produces stable keyword signals across documents.

    \item Policy-specific vocabulary: terms such as ``accommodative,''
    ``tightening'' and ``restrictive'' have an unambiguous direction in Fed
    language, unlike general finance, where context determines polarity.

    \item Different meaning of ``positive'': a general financial sentiment
    model reads good economic news as positive. For monetary policy, strong
    activity and rising prices point toward tightening, which such a model
    is not trained to recognise.
\end{enumerate}

\subsection{Data Collection}

\subsubsection{Federal Reserve Communication Corpus}

The corpus contains 119 Federal Reserve documents from January 2020 to
January 2026, saved as plain text from official sources
(Table~\ref{tab:data_sources}). Files with fewer than 50 words are excluded.

\begin{table}[htbp]
\centering
\caption{Federal Reserve Communication Corpus, January 2020 -- January 2026}
\label{tab:data_sources}
\begin{tabular}{@{}lrrrr@{}}
\toprule
\textbf{Document type} & \textbf{Documents} & \textbf{Mean MPSI} & \textbf{Min} & \textbf{Max} \\
\midrule
FOMC Statements      & 53  & $-6.5$  & $-35.9$ & $23.4$ \\
FOMC Minutes         & 51  & $-12.9$ & $-45.5$ & $17.0$ \\
Economic Outlook     & 9   & $-5.9$  & $-15.1$ & $15.7$ \\
Fed Chair Speeches   & 6   & $-10.5$ & $-22.2$ & $26.1$ \\
\midrule
\textbf{Total}       & \textbf{119} & $-9.4$ & $-45.5$ & $26.1$ \\
\bottomrule
\end{tabular}
\end{table}

FOMC statements and minutes are dated by the meeting date in the file name.
These 104 dated documents form the monthly time series used in the
validation; the 15 speeches and outlook documents are scored and reported in
the descriptive statistics.

\subsubsection{Macroeconomic Variables}

The policy rate is the effective federal funds rate. The main sample uses
the monthly rate table from the original analysis (January 2020 to March
2025). As a check, I repeat every calculation with the official FRED series
\texttt{DFF} (daily, averaged by month), over the same months and over all
months through January 2026.

\subsection{Component 1: Keyword-Based Scoring}

\subsubsection{Dictionary Construction}

I develop a monetary-policy lexicon grounded in Taylor rule theory. It has
three lists: 29 hawkish phrases, 30 dovish phrases and 14 neutral phrases.
Tables~\ref{tab:hawkish_keywords_main} and~\ref{tab:dovish_keywords_main}
give examples by category, and Appendix~\ref{app:dictionary} gives the
complete lists. Table~\ref{tab:taylor_mapping} shows how the phrases map to
Taylor rule components, which makes the index economically interpretable
rather than a black-box sentiment score.

\begin{table}[h!]
\centering
\caption{Hawkish Keywords (Tightening Bias)}
\begin{tabular}{@{}p{3.5cm}p{9cm}@{}}
\toprule
\textbf{Category} & \textbf{Examples} \\
\midrule
Direct policy actions & raise rates, increase rates, rate increase, tighten, tightening, restrictive policy \\
Inflation concerns & elevated inflation, high inflation, rising inflation, inflation risks, overheating \\
Withdrawal of support & reduce accommodation, removing accommodation, withdraw \\
Balance sheet & balance sheet reduction, quantitative tightening, runoff, reducing holdings \\
Pace & gradual increases, expedite, front-load \\
\bottomrule
\end{tabular}
\label{tab:hawkish_keywords_main}
\end{table}

\begin{table}[h!]
\centering
\caption{Dovish Keywords (Easing Bias)}
\begin{tabular}{@{}p{3.5cm}p{9cm}@{}}
\toprule
\textbf{Category} & \textbf{Examples} \\
\midrule
Direct policy actions & lower rates, rate cut, rate decrease, ease, easing, maintain rates \\
Policy support & accommodative, highly accommodative, accommodation, support, supportive \\
Inflation subdued & subdued inflation, low inflation, below target \\
Economic weakness & downside risks, economic weakness \\
Balance sheet and guidance & asset purchases, quantitative easing, patient approach, considerable time, extended period \\
\bottomrule
\end{tabular}
\label{tab:dovish_keywords_main}
\end{table}

\begin{table}[h!]
\centering
\caption{Keyword Mapping to Taylor Rule Components}
\label{tab:taylor_mapping}
\small
\begin{tabular}{@{}p{3cm}p{6cm}p{4cm}@{}}
\toprule
\textbf{Taylor component} & \textbf{Example keywords} & \textbf{Economic interpretation} \\
\midrule
$\phi_\pi(\pi_t - \pi^*)$
& \textit{Hawkish:} elevated inflation, high inflation, inflation risks
& Inflation gap: $\pi_t > \pi^* = 2\%$ \\
& \textit{Dovish:} low inflation, below target, subdued inflation
& Inflation gap: $\pi_t < \pi^*$ \\
\midrule
$\phi_y(y_t - y^*_t)$
& \textit{Hawkish:} overheating
& Output gap: $y_t > y^*_t$ \\
& \textit{Dovish:} downside risks, economic weakness
& Output gap: $y_t < y^*_t$ \\
\midrule
Policy action
& \textit{Hawkish:} raise rates, tightening, restrictive
& $\Delta i_t > 0$ \\
& \textit{Dovish:} lower rates, accommodative, easing
& $\Delta i_t < 0$ \\
\bottomrule
\end{tabular}
\end{table}

\subsubsection{Scoring}

For each document $t$, let $H_t$, $D_t$ and $N_t$ be the number of distinct
hawkish, dovish and neutral phrases that appear in the lower-cased text. Each
phrase is counted once per document, whether it appears once or many times.
The keyword score is the net share of hawkish phrases:

\begin{equation}
\text{Keyword}_t = 100 \times \frac{H_t - D_t}{H_t + D_t + N_t}
\label{eq:keyword_score}
\end{equation}

with $\text{Keyword}_t = 0$ if no phrase appears. The score lies between
$-100$ and $+100$ by construction.

\noindent \textbf{Practical Intuition:}
Equation~\ref{eq:keyword_score} asks a simple question of each document: of
all the policy phrases the Fed used, how many more point toward tightening
than toward easing? Counting each phrase once means a long document that
repeats itself does not receive a more extreme score than a short one, and
the neutral phrases in the denominator pull the score toward zero when the
text is mostly about monitoring and assessment.

\subsection{Component 2: FinBERT Sentiment Analysis}

\subsubsection{Model}

FinBERT \citep{araci2019} is a BERT-base model (110M parameters, 12 layers,
768 hidden units) pre-trained on financial text. The published index uses the
publicly available \texttt{ProsusAI/finbert} checkpoint.

\subsubsection{Document-Level Aggregation}

Each document is split into passages of 400 words with an overlap of 200
words. Passages of 50 words or fewer are dropped, and at most ten passages
per document are scored, evenly spaced through the text. FinBERT returns the
probabilities that a passage is positive, negative or neutral. I average
these probabilities over the passages of document $t$ and define:

\begin{equation}
\text{FinBERT}_t = 100 \times \left( \bar{P}_t(\text{positive}) - \bar{P}_t(\text{negative}) \right)
\label{eq:finbert_aggregation}
\end{equation}

\subsection{Hybrid MPSI Construction}
\label{subsec:hybrid_construction}

\subsubsection{Weight Derivation}

Following Proposition~\ref{prop:hybrid_weights}, the weights are inversely
proportional to the error variance of each signal. I estimate the variances
with the procedure of Section~\ref{sec:theoretical}: the residual variance
from a regression of the monthly federal funds rate on each monthly
component score. Table~\ref{tab:snr_estimates} reports the estimates.

\begin{table}[h!]
\centering
\caption{Signal Precision Estimates and Implied Weights}
\begin{tabular}{@{}lccccc@{}}
\toprule
\textbf{Sample} & \textbf{Months} & $\hat{\sigma}^2_K$ & $\hat{\sigma}^2_F$ & $\hat{w}^*_K$ & $\hat{w}^*_F$ \\
\midrule
Main sample, Jan.\ 2020 -- Mar.\ 2025 & 47 & 2.17 & 4.12 & 0.66 & 0.34 \\
Same months, FRED series              & 47 & 2.25 & 4.16 & 0.65 & 0.35 \\
All months through Jan.\ 2026, FRED   & 55 & 2.43 & 3.79 & 0.61 & 0.39 \\
\bottomrule
\multicolumn{6}{l}{\footnotesize $\hat{w}^*_K = \hat{\sigma}^2_F / (\hat{\sigma}^2_K + \hat{\sigma}^2_F)$. Source: \texttt{replication/paper\_tables\_figures.py}.}
\end{tabular}
\label{tab:snr_estimates}
\end{table}

The keyword signal has about half the error variance of the FinBERT signal
in every sample, so the rule assigns it roughly two thirds of the weight. The
index uses $w_K = 0.70$ and $w_F = 0.30$. Section~\ref{subsec:components}
reports how the results change with other weights.

\subsubsection{Final MPSI Formula}

The index is the weighted sum of the two components:

\begin{equation}
\boxed{\text{MPSI}_t = 0.70 \times \text{Keyword}_t + 0.30 \times \text{FinBERT}_t}
\label{eq:mpsi_final}
\end{equation}

If a document contains no lexicon phrase, $\text{MPSI}_t = \text{FinBERT}_t$.

\begin{table}[htbp]
\centering
\caption{MPSI Interpretation Scale}
\label{tab:mpsi_scale}
\begin{tabular}{cll}
\toprule
\textbf{MPSI range} & \textbf{Stance} & \textbf{Reading} \\
\midrule
$> +10$         & Hawkish  & Language leans toward tighter policy \\
$[-10, +10]$    & Neutral  & Balanced or data-dependent language \\
$< -10$         & Dovish   & Language leans toward easier policy \\
\bottomrule
\end{tabular}
\end{table}

Over the 119 documents the index ranges from $-45.5$ to $+26.1$.

\subsection{Validation Design}

The validation compares the index with the policy rate the Fed actually
set:

\begin{enumerate}[label=\roman*)]
    \item Average the MPSI of all dated documents within each calendar
    month.
    \item Pair each month with that month's federal funds rate.
    \item Compute the Pearson correlation, $R^2$, the two-sided $p$-value and
    the OLS slope of the rate on the index.
\end{enumerate}

I report three specifications side by side: (A) the main sample of 47 months
from January 2020 to March 2025; (B) the same months with the official FRED
series; and (C) every month with a dated document through January 2026 (55
months) with the FRED series. I repeat the calculation by document type, by
component and across the range of weights.

\subsection{Sentence-Level Classifier Evaluation}
\label{subsec:classifier_method}

To evaluate the language-model component on monetary policy text, I use the
public dataset of hand-labelled FOMC sentences of \citet{shah2023}, in which
each sentence is labelled hawkish, dovish or neutral. I compare two models on
the same 476 held-out test sentences: (i) the general-purpose FinBERT model
with its positive, negative and neutral outputs mapped to hawkish, dovish and
neutral; and (ii) the same model fine-tuned on the training sentences. The
fine-tuning settings were fixed in advance: four epochs, learning rate
$2\times10^{-5}$, batch size 16, maximum length 256 tokens, with 15\% of the
training sentences held out for validation and the best epoch chosen by
validation macro F1. The test sentences are used once. As a check on whether
the model learned stance language in general, I also train a version on
sentences from 1996 to 2019 only.

\subsection{Implementation and Reproducibility}

The framework is implemented in Python with Hugging Face Transformers and
PyTorch. The replication package contains the corpus, a frozen copy of the
scoring code, and the scripts that produce every table and figure in this
paper. Running it regenerates the published keyword and FinBERT scores
exactly. Code and data are described in Section~\ref{sub:availability}.

\section{Empirical Results}
\label{sec:results}

This section presents the empirical validation of the MPSI on Federal
Reserve documents from January 2020 to January 2026. I describe the index,
compare it with the policy rate, examine its two components and the weights,
and evaluate the language-model component on labelled FOMC sentences. Every
table and figure is produced by a script in the replication package.

\subsection{The Index Over Time}
\label{subsec:timeseries}

\begin{figure}[htbp]
    \centering
    \includegraphics[width=0.92\textwidth]{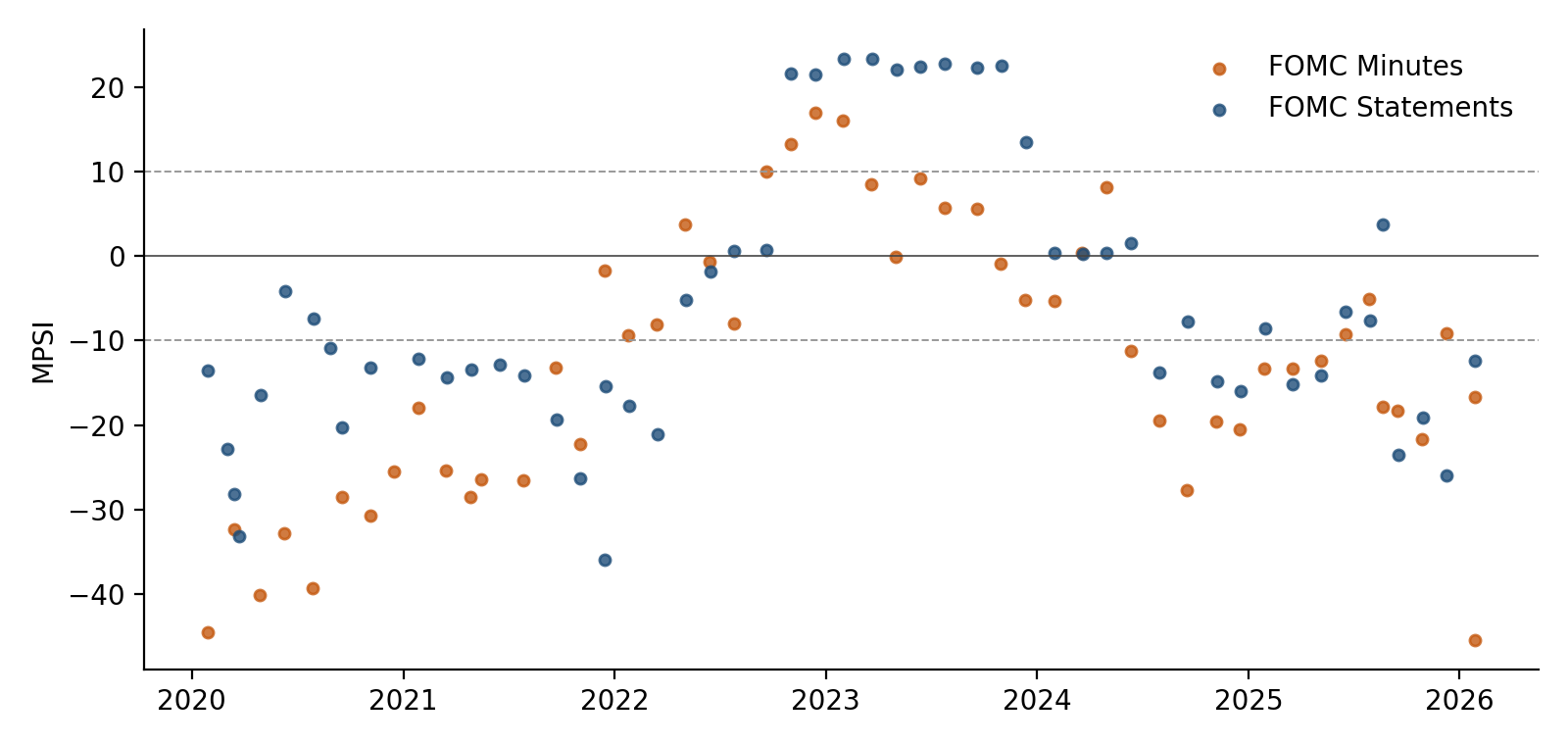}
    \caption{MPSI by document, FOMC statements and minutes, January 2020 to
    January 2026. Dashed lines mark the hawkish ($+10$) and dovish ($-10$)
    thresholds.}
    \label{fig:mpsi_timeseries}
\end{figure}

Figure~\ref{fig:mpsi_timeseries} shows the score of each dated document, and
Table~\ref{tab:mpsi_by_year} summarises all 119 documents by year.

\begin{table}[h!]
\centering
\caption{MPSI Summary Statistics by Year}
\label{tab:mpsi_by_year}
\begin{tabular}{lrrrrrr}
\toprule
\textbf{Year} & \textbf{N} & \textbf{Mean} & \textbf{Median}
              & \textbf{SD} & \textbf{Min} & \textbf{Max} \\
\midrule
2020 & 18 & $-24.7$ & $-26.9$ & 11.8 & $-44.6$ & $-4.1$ \\
2021 & 19 & $-19.4$ & $-19.4$ &  7.9 & $-35.9$ & $-1.7$ \\
2022 & 18 & $+3.2$  & $+0.7$  & 13.8 & $-21.1$ & $+26.1$ \\
2023 & 17 & $+11.2$ & $+13.5$ & 12.7 & $-20.8$ & $+23.4$ \\
2024 & 20 & $-9.0$  & $-10.6$ &  9.8 & $-27.7$ & $+8.1$ \\
2025 & 23 & $-12.6$ & $-13.4$ &  6.8 & $-26.0$ & $+3.8$ \\
2026 &  4 & $-20.5$ & $-14.5$ & 17.1 & $-45.5$ & $-7.4$ \\
\midrule
\textbf{All} & \textbf{119} & $\mathbf{-9.4}$ & $\mathbf{-12.3}$
    & \textbf{15.9} & $\mathbf{-45.5}$ & $\mathbf{+26.1}$ \\
\bottomrule
\multicolumn{7}{l}{\footnotesize $N$ = documents. 2026 covers January only.}
\end{tabular}
\end{table}

The index moves with the policy cycle. It is strongly dovish in 2020 and
2021 (means of $-24.7$ and $-19.4$), when the Fed held rates near zero and
bought assets. It rises by more than 22 points between 2021 and 2022 and
peaks in 2023 (mean $+11.2$) during the fastest tightening in four decades.
It turns dovish again from 2024 as the Fed prepared and then began to lower
rates. Sixteen of the 119 documents are classified hawkish, and all sixteen
fall in 2022 and 2023; no document outside the tightening cycle is hawkish.

\begin{figure}[htbp]
    \centering
    \includegraphics[width=0.92\textwidth]{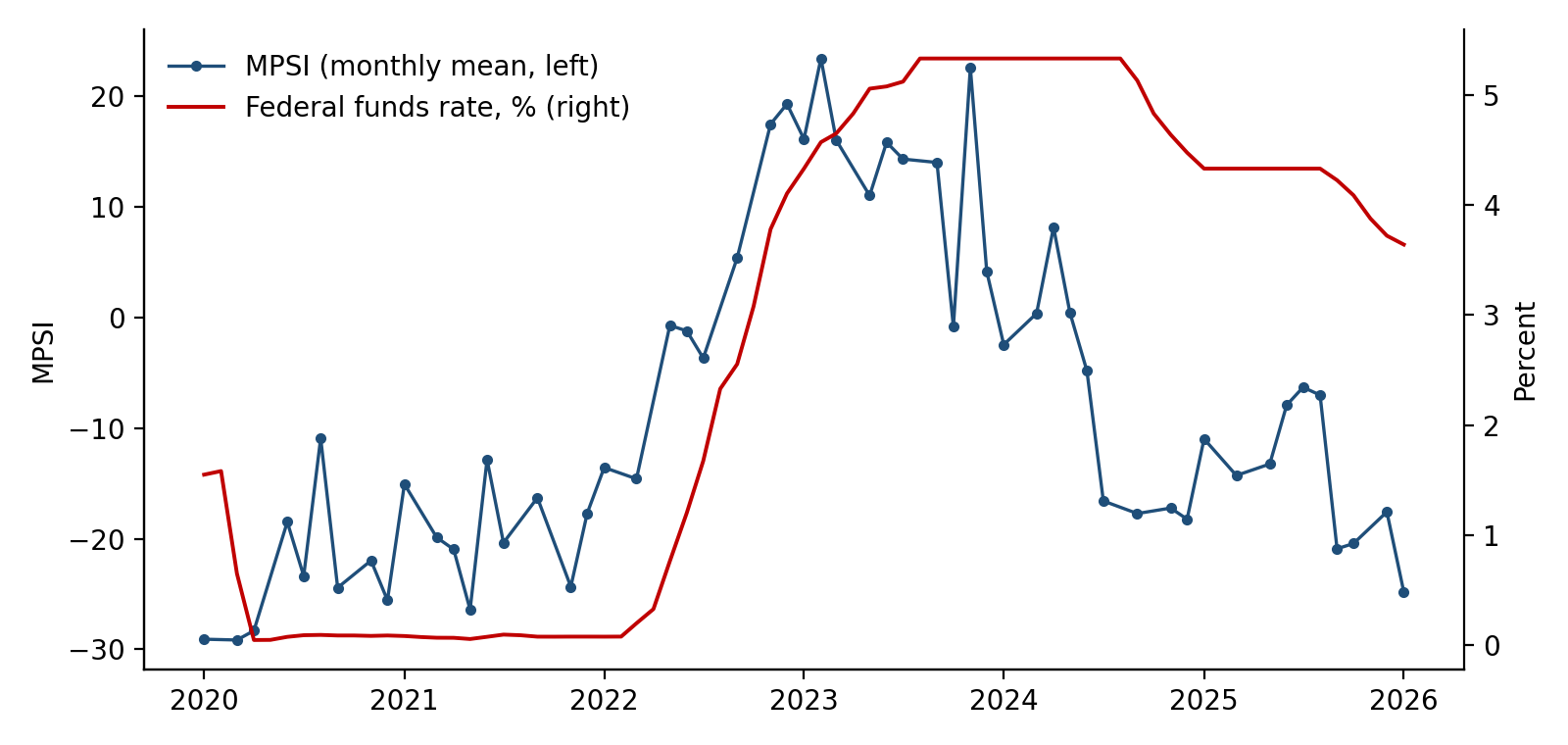}
    \caption{Monthly MPSI (left axis) and the effective federal funds rate
    (right axis), January 2020 to January 2026.}
    \label{fig:mpsi_vs_ffr}
\end{figure}

Table~\ref{tab:phases} groups the monthly index by policy phase, and
Figure~\ref{fig:mpsi_vs_ffr} plots it against the federal funds rate.

\begin{table}[htbp]\centering
\caption{MPSI Across Policy Phases}
\label{tab:phases}
\begin{adjustbox}{max width=\textwidth}
\begin{tabular}{lrrr}
\toprule
\textbf{Phase} & \textbf{Months} & \textbf{Mean MPSI} & \textbf{Mean FFR (\%)} \\
\midrule
Pandemic easing, Jan.\ 2020 -- Dec.\ 2021 & 18 & $-21.4$ & 0.23 \\
Tightening, Jan.\ 2022 -- Jul.\ 2023      & 14 & $+7.5$  & 2.83 \\
Hold at peak, Aug.\ 2023 -- Aug.\ 2024    & 10 & $+2.5$  & 5.33 \\
Easing, Sep.\ 2024 -- Jan.\ 2026          & 13 & $-15.1$ & 4.31 \\
\bottomrule
\multicolumn{4}{l}{\footnotesize Months = months with at least one dated document.}
\end{tabular}
\end{adjustbox}
\end{table}

The four phases are clearly separated. The index averages $-21.4$ during the
pandemic easing, rises to $+7.5$ while rates were being raised, eases to
$+2.5$ while the rate was held at its peak, and falls to $-15.1$ once cuts
began. The reading during the hold is informative: the rate was at its
highest, but the Fed's language had already stopped pointing toward further
increases, and the index reflects that change in language.

\subsection{MPSI--Federal Funds Rate Correlation}
\label{subsec:correlation}

Table~\ref{tab:correlation_summary} reports the correlation between the
monthly MPSI and the federal funds rate.

\begin{table}[htbp]
\centering
\caption{Monthly MPSI and the Federal Funds Rate}
\label{tab:correlation_summary}
\begin{adjustbox}{max width=\textwidth}
\begin{tabular}{lrrrrr}
\toprule
\textbf{Sample} & \textbf{Months} & $r$ & $R^2$ & \textbf{OLS slope} & $p$\textbf{-value} \\
\midrule
(A) Main sample, Jan.\ 2020 -- Mar.\ 2025          & 47 & 0.689 & 0.475 & 0.102 & $<0.001$ \\
(B) Same months, official FRED series              & 47 & 0.681 & 0.464 & 0.101 & $<0.001$ \\
(C) All months with a document, through Jan.\ 2026 & 55 & 0.601 & 0.362 & 0.089 & $<0.001$ \\
\bottomrule
\multicolumn{6}{l}{\footnotesize Regression for (A):
    $\widehat{\text{FFR}} = 3.320 + 0.102\times\text{MPSI}$.} \\
\multicolumn{6}{l}{\footnotesize Source: \texttt{replication/ffr\_validation.py}.}
\end{tabular}
\end{adjustbox}
\end{table}

\begin{figure}[htbp]
    \centering
    \includegraphics[width=0.62\textwidth]{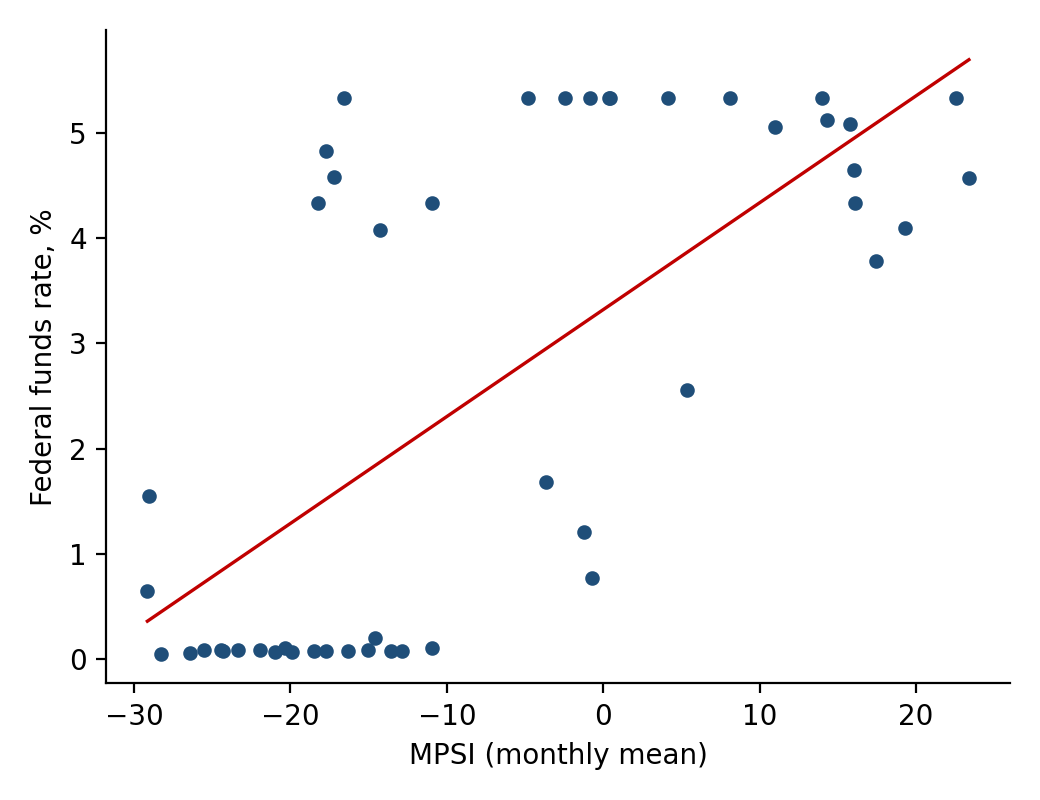}
    \caption{Monthly MPSI and the federal funds rate, main sample (47
    months), with the OLS fit
    $\widehat{\text{FFR}} = 3.320 + 0.102\times\text{MPSI}$.}
    \label{fig:reg_results}
\end{figure}

In the main sample the correlation is $r = 0.689$ ($p < 0.001$), and the
index accounts for 47.5\% of the variation in the policy rate. A 10-point
higher MPSI is associated with a federal funds rate about one percentage
point higher (Figure~\ref{fig:reg_results}). The result does not depend on
the rate series: with the official FRED data over the same months the
correlation is 0.681. Extending the sample through January 2026 gives 0.601.
The lower value in the longest sample reflects the period from late 2024, in
which the Fed's language turned dovish while the level of the rate remained
well above its 2020--2021 values.

\subsection{MPSI by Document Type}
\label{subsec:doctype}

The relationship holds for the two main document types separately
(Table~\ref{tab:mpsi_doctype}). FOMC statements, which are short and state
the decision directly, correlate with the policy rate at 0.679 in the main
sample. Minutes, which are long and report the range of views in the
Committee, correlate at 0.570. Minutes are also more dovish on average
($-12.9$ against $-6.5$ for statements; Table~\ref{tab:data_sources}),
because they discuss risks and alternative views at length.

\begin{table}[htbp]\centering
\caption{Correlation with the Federal Funds Rate by Document Type}
\label{tab:mpsi_doctype}
\begin{adjustbox}{max width=\textwidth}
\begin{tabular}{lrrr}
\toprule
\textbf{Document type} & \textbf{Months (A / C)} & $r$ \textbf{(main sample)} & $r$ \textbf{(all months, FRED)} \\
\midrule
FOMC Statements & 42 / 50 & 0.679 & 0.557 \\
FOMC Minutes    & 42 / 50 & 0.570 & 0.510 \\
\bottomrule
\multicolumn{4}{l}{\footnotesize All $p < 0.001$. Source: \texttt{replication/component\_checks.py}.}
\end{tabular}
\end{adjustbox}
\end{table}

\subsection{Components and Weights}
\label{subsec:components}

Table~\ref{tab:components} separates the index into its two components.

\begin{table}[htbp]\centering
\caption{Correlation with the Federal Funds Rate by Component}
\label{tab:components}
\begin{adjustbox}{max width=\textwidth}
\begin{tabular}{lrrr}
\toprule
\textbf{Score} & \textbf{(A) Main} & \textbf{(B) FRED, same months} & \textbf{(C) FRED, all months} \\
\midrule
Policy keyword lexicon only         & 0.769    & 0.763    & 0.709 \\
General-purpose FinBERT only        & $-0.473$ & $-0.476$ & $-0.474$ \\
Hybrid MPSI (0.70 / 0.30)           & 0.689    & 0.681    & 0.601 \\
\bottomrule
\multicolumn{4}{l}{\footnotesize Source: \texttt{replication/component\_checks.py}.}
\end{tabular}
\end{adjustbox}
\end{table}

Two findings stand out. First, the Taylor-rule lexicon is the strength of the
index: on its own it correlates with the policy rate at 0.769. A short,
theory-based list of phrases captures most of what the Fed's text reveals
about its stance, which supports the paper's central premise that economic
theory should guide the design of text measures.

Second, the general-purpose language model does not carry the same signal.
Its score is negatively related to the policy rate. A likely reason is the one
anticipated in Section~\ref{sec:methodology}: the model was trained to
separate good financial news from bad, and in monetary policy the two
dimensions differ. Strong growth and firm prices read as positive news but
point toward tighter policy, while the supportive language of an easing
cycle reads as positive although the stance is dovish. This is direct
evidence that monetary policy text needs a language model trained on
monetary policy text, which Section~\ref{subsec:classifier} takes up.

\begin{figure}[htbp]
    \centering
    \includegraphics[width=0.62\textwidth]{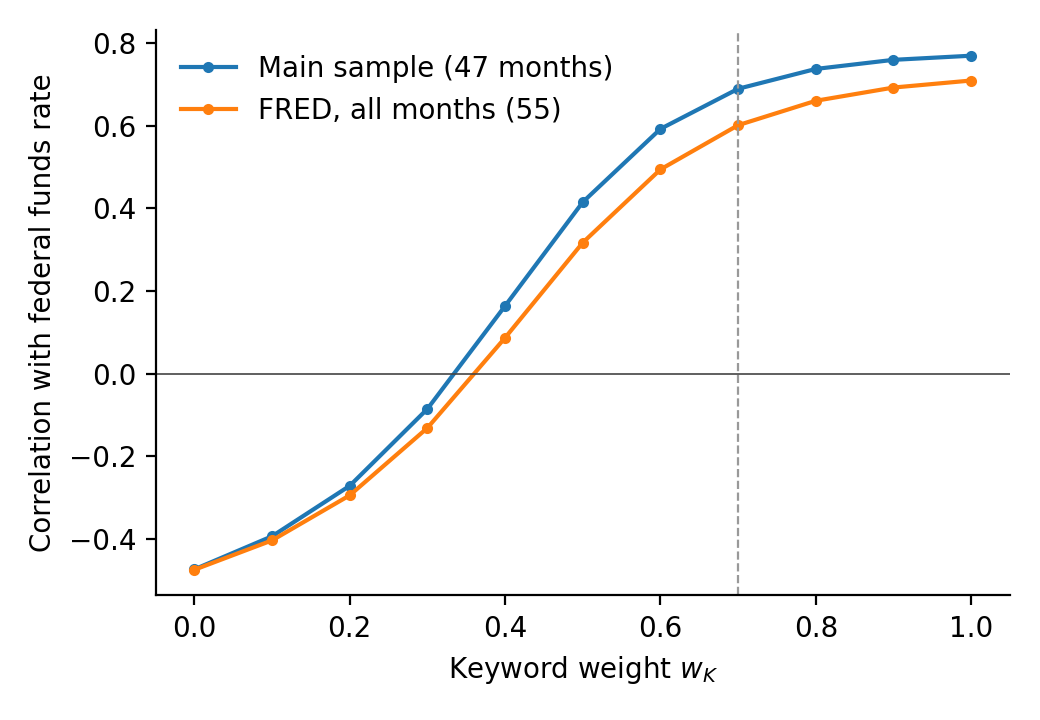}
    \caption{Correlation of the monthly index with the federal funds rate as
    a function of the keyword weight $w_K$. The dashed line marks the
    published weight of 0.70.}
    \label{fig:weights}
\end{figure}

The precision-weighting rule responds to this difference in the right
direction: it assigns the lexicon about twice the weight of the language
model (Table~\ref{tab:snr_estimates}). Figure~\ref{fig:weights} shows the
correlation for every keyword weight between 0 and 1. It rises steadily with
the weight on the lexicon and is high and stable from $w_K = 0.7$ upward
(0.689 at 0.7, 0.737 at 0.8, 0.769 at 1.0; Appendix
Table~\ref{tab:weight_sensitivity}). The published weight of 0.70 therefore
sits at the start of the high-correlation range, and replacing the
general-purpose model with a domain-trained one is the natural way to raise
the contribution of the second signal.

\subsection{Timing}
\label{subsec:leadlag}

The index and the policy rate move together at every lead and lag from $-6$
to $+6$ months (Appendix Table~\ref{tab:leadlag}); the correlation of
MPSI$_t$ with the rate three months later is 0.730 and with the rate three
months earlier is 0.423. Both series are highly persistent over a single
easing--tightening--easing cycle, and these level correlations confirm
their co-movement. I therefore present the MPSI as a measure of the Fed's
communicated stance. Dating each document by its public release and
extending the sample to several policy cycles are the next steps in
studying its predictive content.

\subsection{A Domain-Trained Language Model}
\label{subsec:classifier}

Table~\ref{tab:classifier} evaluates the language-model component directly,
on 476 hand-labelled FOMC sentences held out from training
(Section~\ref{subsec:classifier_method}).

\begin{table}[htbp]\centering
\caption{Stance Classification of Held-Out FOMC Sentences ($n = 476$)}
\label{tab:classifier}
\begin{tabular}{lrr}
\toprule
\textbf{Model} & \textbf{Accuracy} & \textbf{Macro F1} \\
\midrule
General-purpose FinBERT (no fine-tuning)            & 46.6\% & 0.457 \\
FinBERT fine-tuned on FOMC sentences                & 64.1\% & 0.627 \\
FinBERT fine-tuned on 1996--2019 sentences only     & 61.3\% & 0.591 \\
\midrule
Always ``neutral'' (floor)                          & 47.3\% &       \\
\bottomrule
\multicolumn{3}{l}{\footnotesize Hand-labelled sentences from \citet{shah2023}; one train/test split.}
\end{tabular}
\end{table}

The general-purpose model classifies 46.6\% of the sentences correctly,
which is no better than labelling every sentence neutral (47.3\%). After
fine-tuning on Federal Reserve sentences the same model classifies 64.1\%
correctly, and macro F1 rises from 0.457 to 0.627. The gain is not an
artefact of the model having seen the sample period: trained only on
sentences from 1996 to 2019, it still classifies 61.3\% correctly.

These results explain the component finding of
Section~\ref{subsec:components} and show how to address it. A
general financial model fails on Fed language; domain training corrects much
of the gap. The next version of the MPSI replaces the general-purpose model
with the domain-trained one, classifies individual sentences, and dates each
document by its public release.

\subsection{Scope and Limitations}
\label{subsec:limitations}

Four limitations define the scope of these results. First, the sample covers
one policy cycle; the co-movement documented here should be confirmed on
earlier cycles. Second, statements and minutes are dated by the meeting,
whereas minutes are published about three weeks later. Third, phrases are
matched as character strings, so a short phrase can be found inside a longer
word (``ease'' inside ``increase''); a whole-word match is used in the next
version. Fourth, the classifier results come from one data split and will be
repeated on others. None of these affects the reproducibility of the numbers
reported, and each is addressed in the ongoing work described in the
replication package (\texttt{ROADMAP.md}).

\section{Implications}
\label{sec:implications}

\subsection{Households, Businesses and the Public}

Expectations of Federal Reserve policy feed into the interest rates that
households and businesses pay on mortgages, car loans and credit. The Fed's
statements, however, are written in technical language that few people
outside financial markets can interpret. MPSI turns each communication into
one number on a fixed scale, published free of charge with its method and
data. A reader can see whether the Fed's language leaned toward higher or
lower rates, how it changed from the previous meeting, and how it compares
with earlier periods. The index is a measure of what the Fed said. It is
information for the public and is not investment advice.

The sums that depend on reading the Fed correctly are large. In 2013 the
Chair's remark that asset purchases might slow, made without any change in
the policy rate, was followed by a rise in the 10-year Treasury yield from
1.66\% on May 1 to 2.98\% on September 5, an increase of 1.32 percentage
points, and mortgage rates rose with it. Federal debt held by the public
stands at about \$32.95 trillion and home mortgage debt at about \$14.01
trillion.\footnote{Sources: 10-year Treasury yield, FRED series DGS10; debt
held by the public, U.S. Treasury, \textit{Debt to the Penny}, November 24,
2026; home mortgage debt, FRED series HHMSDODNS, 2026:Q2.} On balances of
this size, a difference of five basis points (0.05 percentage point) in
borrowing rates corresponds to about \$16.5 billion a year in federal
interest and about \$7.0 billion a year in mortgage interest. For a single
household, a 30-year mortgage of \$400,000 at 6.75\% rather than 6.50\% costs
about \$66 more a month, or roughly \$23,800 over the life of the loan. These
figures are arithmetic on public data. They show the scale of what Federal
Reserve communication touches, and why a free and verifiable reading of that
communication has public value; they are not an estimate of an effect of the
index on interest rates.

\subsection{Central Banks}

MPSI enables communication monitoring:

\begin{enumerate}
    \item Internal consistency checks: a persistent gap between the scores
    of statements and minutes for the same meeting indicates that the two
    documents convey different emphases.

    \item Speaker alignment: scoring individual officials' speeches on the
    same scale shows how far speakers differ from the Committee's statement.

    \item Public understanding: a simple, public reading of each statement
    gives the central bank a reference point for how its language is likely
    to be received.
\end{enumerate}

\subsection{Financial Markets}

For market participants the index offers a consistent, transparent second
reading of tone and a history against which to compare a new statement. It
is available in real time, and the tests in this paper confirm its
co-movement with the policy rate across the full 2020--2026 cycle.

\subsection{Academic Research}

The MPSI opens several avenues for empirical research. First, it provides a
free, reproducible stance series that can be combined with other data.
Second, the component results show where text-based policy measures gain
most from better language models, and the classifier evaluation gives a
baseline for that work. Third, the lexicon can be separated into
inflation-focused and employment-focused parts to study how the Committee's
emphasis varies over time.

\section{Conclusion}
\label{sec:conclusion}

This paper shows that economic theory should guide the design of text
measures and not merely validate their outputs. The MPSI combines a
Taylor-rule lexicon with a language model, using weights derived from
precision weighting. The findings are:
\begin{enumerate}[label=\roman*)]
    \item The index tracks the policy rate. It explains 47.5\% of the
      variation in the federal funds rate ($r = 0.689$) in the main sample,
      with similar results under an official rate series, and it follows
      each of the four phases of the 2020--2026 policy cycle.
    \item The theory-based lexicon is the stronger signal ($r = 0.769$ on
      its own), which is what the precision-weighting rule implies.
    \item A general-purpose financial language model fails on Federal
      Reserve language, and training on Federal Reserve sentences corrects
      much of the gap (accuracy of 46.6\% against 64.1\%).
    \item For financial markets, the index is a transparent, real-time
      reading of Federal Reserve communication, and the tests in this paper
      confirm its co-movement with the policy rate.
    \item Every result is reproducible from public code and data.
\end{enumerate}

As central bank communication becomes an increasingly important policy
tool, automated and open text analysis becomes useful infrastructure for
macroeconomics and for the public. The MPSI demonstrates that such tools can
be theoretically grounded in established frameworks like the Taylor rule and
fully transparent. The next version builds on the domain-trained language
model, release-dated documents and a longer history. Ultimately, the future
of NLP in economics lies not in replacing economic theory with neural
networks, but in the disciplined combination of both.

\subsection{Availability}
\label{sub:availability}
The codebase, corpus and scores are available at:
\begin{itemize}
    \item \textbf{Code \& Data:} \url{https://github.com/kw3ku/MPSI}
    \item \textbf{Interactive Dashboard:} \url{https://fedmpsi.com}
\end{itemize}

\clearpage
\bibliography{citation}

\clearpage
\section{Appendix}

\subsection{Mathematical Proofs}
\label{app:proofs}

\subsubsection{Proof of Proposition 2: Variance-Minimizing Hybrid Signal}
\label{app:proof_prop2}

\textbf{Proposition 2.} \textit{Let $S_K = \theta_t + \epsilon_K$ and
$S_F = \theta_t + \epsilon_F$ be keyword and FinBERT signals with
measurement error variances $\sigma^2_K$ and $\sigma^2_F$ respectively,
where $\text{Cov}(\epsilon_K, \epsilon_F) = 0$. The minimum-variance
unbiased estimator is:}
\begin{equation}
    \hat{\theta}_t = w^*_K S_K + w^*_F S_F
\end{equation}
\textit{where}
\begin{equation}
    w^*_K = \frac{\sigma^2_F}{\sigma^2_K + \sigma^2_F}, \qquad
    w^*_F = \frac{\sigma^2_K}{\sigma^2_K + \sigma^2_F}
\end{equation}
\textit{and the resulting variance satisfies:}
\begin{equation}
    \text{Var}(\hat{\theta}_t - \theta_t) =
    \frac{\sigma^2_K \cdot \sigma^2_F}{\sigma^2_K + \sigma^2_F}
    < \min\{\sigma^2_K,\, \sigma^2_F\}
\end{equation}

\begin{proof}
The hybrid estimator error is:
\begin{equation}
    \hat{\theta}_t - \theta_t = w_K \epsilon_K + w_F \epsilon_F
\end{equation}

Its variance, using the assumption of uncorrelated errors, is:
\begin{align}
    \text{Var}(\hat{\theta}_t - \theta_t)
        &= w^2_K \sigma^2_K + w^2_F \sigma^2_F \notag \\
        &= w^2_K \sigma^2_K + (1 - w_K)^2 \sigma^2_F
        \quad \text{(since } w_F = 1 - w_K\text{)}
\end{align}

Minimizing with respect to $w_K$ by taking the first-order condition:
\begin{equation}
    \frac{\partial}{\partial w_K}
    \left[ w^2_K \sigma^2_K + (1-w_K)^2 \sigma^2_F \right]
    = 2w_K \sigma^2_K - 2(1 - w_K)\sigma^2_F = 0
\end{equation}

Solving for $w_K$:
\begin{align}
    w_K \sigma^2_K &= (1 - w_K)\sigma^2_F \notag \\
    w_K(\sigma^2_K + \sigma^2_F) &= \sigma^2_F \notag \\
    w^*_K &= \frac{\sigma^2_F}{\sigma^2_K + \sigma^2_F}
\end{align}

Substituting $w^*_K$ back into the variance expression:
\begin{align}
    \text{Var}(\hat{\theta}_t - \theta_t)
        &= \left(\frac{\sigma^2_F}{\sigma^2_K + \sigma^2_F}\right)^2 \sigma^2_K
         + \left(\frac{\sigma^2_K}{\sigma^2_K + \sigma^2_F}\right)^2 \sigma^2_F
         \notag \\
        &= \frac{\sigma^2_K \sigma^2_F (\sigma^2_F + \sigma^2_K)}
               {(\sigma^2_K + \sigma^2_F)^2} \notag \\
        &= \frac{\sigma^2_K \cdot \sigma^2_F}{\sigma^2_K + \sigma^2_F}
\end{align}

Since $\frac{\sigma^2_K \sigma^2_F}{\sigma^2_K + \sigma^2_F}
< \min\{\sigma^2_K, \sigma^2_F\}$ by the harmonic mean property, the hybrid
estimator strictly dominates either individual signal. \qed
\end{proof}

\noindent\textbf{Empirical Application.}
Using the residual variances of Table~\ref{tab:snr_estimates} (main sample),
$\hat{\sigma}^2_K = 2.17$ and $\hat{\sigma}^2_F = 4.12$, yielding:
\begin{equation}
    \hat{w}^*_K
        = \frac{4.12}{2.17 + 4.12}
        = 0.66 \approx 0.70
\end{equation}
so the 70/30 weighting follows the precision-weighting rule for Federal
Reserve communications.

\subsubsection{Proof of Formal Proposition~1: Taylor Rule 
    Information Revelation}
\label{app:proof_prop1}

\textbf{Proposition.} \textit{If the Federal Reserve follows a Taylor-type rule
and communicates truthfully, then MPSI contains information about future policy
changes:}
\begin{equation}
    \mathbb{E}[\Delta i_{t,t+k} \mid \text{MPSI}_t,\, \mathcal{I}_t]
    = \gamma_0 + \gamma_1 \cdot \text{MPSI}_t, \quad \gamma_1 > 0
\end{equation}

\begin{proof}
The proof proceeds in seven steps.

\medskip
\noindent\textbf{Step 1: Taylor rule decomposition.}
\begin{equation}
    i_t = r^* + \pi_t + \phi_\pi(\pi_t - \pi^*) + \phi_y(y_t - y^*_t)
\end{equation}

\noindent\textbf{Step 2: Decomposition of rate changes.}
Taking differences between $t$ and $t+k$:
\begin{align}
    \Delta i_{t,t+k} &= i_{t+k} - i_t \notag \\
        &= (1+\phi_\pi)(\pi_{t+k} - \pi_t)
         + \phi_y\left[(y_{t+k} - y^*_{t+k}) - (y_t - y^*_t)\right]
\end{align}

\noindent\textbf{Step 3: Information advantage.}
The Fed's superior information set $\Omega_t \supset \mathcal{I}^{\text{public}}_t$
enables better forecasts:
\begin{equation}
    \mathbb{E}_{\text{Fed},t}[\Delta i_{t,t+k}]
    = \mathbb{E}_t[\Delta i_{t,t+k} \mid \mathcal{I}^{\text{public}}_t]
    + \text{Info Advantage}_t
\end{equation}

\noindent\textbf{Step 4: Communication reveals forecast.}
The Fed communicates $\mathbb{E}_{\text{Fed},t}[\Delta i_{t,t+k}]$ via text
$D_t$. By the law of iterated expectations:
\begin{equation}
    \mathbb{E}_t[\Delta i_{t,t+k} \mid D_t]
    = \mathbb{E}_{\text{Fed},t}[\Delta i_{t,t+k}] + \xi_t
\end{equation}
where $\xi_t$ captures strategic ambiguity.

\noindent\textbf{Step 5: MPSI extraction.}
MPSI extracts this forecast via hybrid NLP:
\begin{equation}
    \text{MPSI}_t
    = g\!\left(\mathbb{E}_{\text{Fed},t}[\Delta i_{t,t+k}]\right) + \epsilon_t
\end{equation}
where $g(\cdot)$ is a monotonic function (keywords + FinBERT) and $\epsilon_t$
is measurement error.

\noindent\textbf{Step 6: Rational expectations.}
Realized policy equals Fed forecast plus orthogonal shock:
\begin{equation}
    \Delta i_{t,t+k}
    = \mathbb{E}_{\text{Fed},t}[\Delta i_{t,t+k}] + u_{t+k},
    \quad \mathbb{E}_t[u_{t+k}] = 0
\end{equation}

\noindent\textbf{Step 7: Linear approximation.}
Combining Steps 5--6 and linearizing $g^{-1}(\cdot) \approx \gamma_1 \cdot (\cdot)$:
\begin{equation}
    \mathbb{E}[\Delta i_{t,t+k} \mid \text{MPSI}_t]
    = \gamma_0 + \gamma_1 \cdot \text{MPSI}_t
\end{equation}
where $\gamma_1 > 0$ holds if: (i) the Fed follows the Taylor rule
systematically, (ii) communication is informative, and (iii) extraction noise
is not too large ($\text{SNR} > 1$). \qed
\end{proof}

\subsubsection{Information-Theoretic Weight Derivation}
\label{app:snr_derivation}

Define signal-to-noise ratios for each component:
\begin{equation}
    \text{SNR}_K = \frac{\text{Var}(\theta_t)}{\sigma^2_K}, \qquad
    \text{SNR}_F = \frac{\text{Var}(\theta_t)}{\sigma^2_F}
\end{equation}

The optimal weights simplify to:
\begin{equation}
    w^*_K = \frac{\text{SNR}_K}{\text{SNR}_K + \text{SNR}_F}
          = \frac{\sigma^2_F}{\sigma^2_K + \sigma^2_F}
\end{equation}

Using the residual variances from the regressions of the monthly federal
funds rate on each component (main sample, 47 months):
\begin{align}
    \hat{\sigma}^2_K &= \frac{1}{T}\sum^T_{t=1} \hat{\epsilon}^2_{K,t}
                     = 2.17 \\
    \hat{\sigma}^2_F &= \frac{1}{T}\sum^T_{t=1} \hat{\epsilon}^2_{F,t}
                     = 4.12
\end{align}

Therefore:
\begin{align}
    \hat{w}^*_K &= \frac{4.12}{2.17 + 4.12} = 0.66, \qquad
    \hat{w}^*_F = 0.34 \notag
\end{align}
The index uses the rounded weights $w_K = 0.70$ and $w_F = 0.30$.

\subsection{Complete Monetary Policy Keyword Dictionary}
\label{app:dictionary}

The complete lexicon used in the keyword component is listed below. Phrases
are matched in lower-cased text and each phrase counts once per document.

\textbf{Hawkish (29):} tighten, tightening, raise rates, raising rates,
increase rates, increasing rates, rate increase, reduce accommodation,
removing accommodation, withdraw, restrict, restrictive, restrictive policy,
inflation risk, inflation risks, overheating, elevated inflation, high
inflation, rising inflation, appropriate to raise, appropriate to increase,
gradually raising, gradual increases, balance sheet reduction, quantitative
tightening, runoff, reducing holdings, expedite, front-load.

\textbf{Dovish (30):} ease, easing, lower rates, lowering rates, decrease
rates, decreasing rates, rate decrease, rate cut, accommodate, accommodation,
accommodative, support, supportive, highly accommodative, downside risk,
downside risks, economic weakness, subdued inflation, low inflation, below
target, appropriate to maintain, maintain rates, asset purchases, purchase
assets, quantitative easing, remain patient, patient approach, patient
stance, considerable time, extended period.

\textbf{Neutral (14):} monitor, monitoring, assess, assessing, evaluate,
evaluating, review, reviewing, consider, considering, data-dependent,
flexible, appropriate, outlook.

\subsection{Additional Results}
\label{app:robustness}

\subsubsection{Weight Sensitivity}

\begin{table}[h!]\centering
\caption{Correlation with the Federal Funds Rate by Keyword Weight $w_K$}
\label{tab:weight_sensitivity}
\begin{adjustbox}{max width=\textwidth}
\begin{tabular}{lrrr}
\toprule
$w_K$ & \textbf{(A) Main} & \textbf{(B) FRED, same months} & \textbf{(C) FRED, all months} \\
\midrule
0.0 & $-0.473$ & $-0.476$ & $-0.474$ \\
0.1 & $-0.393$ & $-0.398$ & $-0.403$ \\
0.2 & $-0.271$ & $-0.277$ & $-0.294$ \\
0.3 & $-0.085$ & $-0.093$ & $-0.131$ \\
0.4 & 0.164 & 0.154 & 0.087 \\
0.5 & 0.415 & 0.405 & 0.317 \\
0.6 & 0.592 & 0.583 & 0.494 \\
0.7 (published) & 0.689 & 0.681 & 0.601 \\
0.8 & 0.737 & 0.729 & 0.660 \\
0.9 & 0.759 & 0.752 & 0.692 \\
1.0 & 0.769 & 0.763 & 0.709 \\
\bottomrule
\multicolumn{4}{l}{\footnotesize Source: \texttt{replication/component\_checks.py}.}
\end{tabular}
\end{adjustbox}
\end{table}

\subsubsection{Leads and Lags}

\begin{table}[h!]\centering
\caption{Correlation of MPSI$_t$ with the Federal Funds Rate at $t+k$ Months}
\label{tab:leadlag}
\small
\begin{adjustbox}{max width=\textwidth}
\begin{tabular}{lrrrrrrrrrrrrr}
\toprule
$k$ & $-6$ & $-5$ & $-4$ & $-3$ & $-2$ & $-1$ & $0$ & $+1$ & $+2$ & $+3$ & $+4$ & $+5$ & $+6$ \\
\midrule
$r$ & 0.22 & 0.29 & 0.35 & 0.42 & 0.48 & 0.54 & 0.60 & 0.64 & 0.68 & 0.73 & 0.76 & 0.77 & 0.79 \\
\bottomrule
\multicolumn{14}{l}{\footnotesize FRED series, full monthly calendar. $k>0$: the index precedes the rate. Source: \texttt{replication/ffr\_validation.py}.}
\end{tabular}
\end{adjustbox}
\end{table}

Both series are persistent in levels over a single policy cycle, so these
correlations describe co-movement (Section~\ref{subsec:leadlag}).

\subsection{Data Details}
\label{app:data}

\subsubsection{Corpus}

Documents were saved as UTF-8 plain text in four groups: FOMC statements
(53), FOMC minutes (51), Economic Outlook documents (9) and Chair speeches
(6). The replication package redistributes 118 of the 119 documents together
with a manifest that lists every file with its SHA-256 checksum and word
count; one speech transcript from a third-party source is identified by
checksum only. Of the 119 documents, 16 are classified hawkish, 39 neutral
and 64 dovish.

\subsubsection{Federal Funds Rate Alignment}

Monthly MPSI is the mean score of the dated documents in each calendar
month. The main sample pairs it with the monthly rate table used in the
original analysis (January 2020 to March 2025). Specifications (B) and (C)
use the FRED series \texttt{DFF}, averaged by month from a snapshot stored in
the replication package so that results do not change when the series is
revised.

\subsection{Sentence Classifier Details}
\label{app:finbert}

\begin{table}[htbp]
\centering
\caption{Fine-Tuning Configuration}
\label{tab:finbert_config}
\begin{tabular}{ll}
\toprule
\textbf{Setting} & \textbf{Value} \\
\midrule
Base model & \texttt{ProsusAI/finbert} (classification layer re-initialised) \\
Labels & hawkish, dovish, neutral \\
Data & hand-labelled FOMC sentences \citep{shah2023} \\
Validation & 15\% of training sentences, stratified by label \\
Epochs & 4 (best epoch chosen by validation macro F1) \\
Learning rate & $2\times10^{-5}$, 10\% warm-up, linear decay \\
Batch size & 16 \\
Maximum length & 256 tokens \\
Optimiser & AdamW, weight decay 0.01 \\
Test set & 476 sentences, used once \\
\bottomrule
\end{tabular}
\end{table}

\subsection{Replication Code}
\label{app:code}

The complete codebase, corpus and replication instructions are publicly
available (Section~\ref{sub:availability}). The scoring rule is reproduced
below for reference.

\begin{verbatim}
# Keyword score: distinct phrases present in the lower-cased text
H = sum(1 for kw in HAWKISH_KEYWORDS if kw in text_lower)
D = sum(1 for kw in DOVISH_KEYWORDS  if kw in text_lower)
N = sum(1 for kw in NEUTRAL_KEYWORDS if kw in text_lower)
keyword = 100 * (H - D) / (H + D + N) if (H + D + N) > 0 else 0

# FinBERT score: average class probabilities over up to ten
# 400-word passages (200-word overlap), ProsusAI/finbert
finbert = 100 * (p_positive - p_negative)

# Hybrid index
mpsi = 0.70 * keyword + 0.30 * finbert   # finbert alone if no phrase found
stance = "Hawkish" if mpsi > 10 else "Dovish" if mpsi < -10 else "Neutral"
\end{verbatim}

To regenerate every table and figure in this paper:

\begin{verbatim}
pip install -r requirements.txt
bash replication/run_all.sh
python replication/component_checks.py
python replication/paper_tables_figures.py
\end{verbatim}

\end{document}